\pdfoutput=1
\documentclass[aps,floatfix,groupedaddress,superscriptaddress,longbibliography,nofootinbib,notitlepage,showpacs,10pt]{revtex4-1}
\usepackage{fix-cm}
\usepackage{graphicx,graphics,times,bm,bbm,bbold,amssymb,soul}
\usepackage[T1]{fontenc}
\usepackage{tikz}
\usepackage{booktabs}
 \usepackage{relsize}
 \usepackage{mathtools}
\usepackage{esint}
\usepackage{yfonts}
\usepackage{mathrsfs}
\usepackage{enumitem}
\usepackage{amsthm,mathtools,amsmath,amsfonts,dsfont,color,xcolor}
\usepackage[bookmarksnumbered,colorlinks,plainpages]
{hyperref}
\hypersetup{
     colorlinks = true,
     citecolor  = blue,
     urlcolor   = blue}

\newcommand{\PV}{\mathrm{PV}\!}
\newcommand{\dd}{\mathrm{d}}
\newcommand{\ee}{\mathrm{e}}

\newtheorem{theorem}{Theorem}
\newtheorem{remark}[theorem]{Remark}

\newtheorem{proposition}[theorem]{Proposition}
\newtheorem{corollary}[theorem]{Corollary}

\begin{document}

\title{Statistical behavior of the von Neumann entropy
for large continuous variable systems}

\author{Stefano Mancini}
\email[]{stefano.mancini@unicam.it}
\affiliation{School of Science and Technology, University of Camerino, 62032 Camerino, Italy}
\affiliation{INFN Sezione di Perugia, 06123 Perugia, Italy}

\date{\today}

\begin{abstract}
We study the statistical behavior of the bipartite entanglement of pure Gaussian states of $2n$ bosonic modes with a fixed energy, on the signal--idler submanifold, i.e.\ $n$ two-mode squeezed pairs acted on by local passive unitaries. The symplectic eigenvalues of the reduced state are weighted by the exponential of the von Neumann entropy at inverse temperature $\beta$, which defines a Coulomb gas on a simplex. At positive $\beta$ the equilibrium density is a one-cut density with soft edges, determined by three conditions that we write in closed form for every value of the energy parameter $\delta$; for large $\delta$ it reduces to a Marchenko--Pastur law. The gap closes at a positive critical value $\beta_{c1}(\delta)=(3+\sqrt{9+16\delta})/(4\delta)$, with a singularity of the free energy of fourth order. At negative $\beta$ the density acquires a hard edge at the vacuum, and for $\beta<\beta_{c2}(\delta)$, known exactly in parametric form with $\beta_{c2}\simeq-2-4/(9\delta)$ at large $\delta$, one eigenvalue detaches from the bulk and carries a finite fraction of the energy. This transition is of second order at finite $\delta$ and becomes a jump to a separable state at large $\delta$. Typical states are far from maximally entangled, in contrast to the finite-dimensional case, to which we compare the phase structure. For the invariant measure on all pure Gaussian states with balanced parties, we integrate out the local degrees of freedom exactly for any number of modes, and obtain the joint density of the symplectic eigenvalues in closed form. In this ensemble the differences are sharper: no eigenvalue detaches, and the closing of the gap is the only transition.
\end{abstract}

\maketitle

%%%%%%%%%%%%%%%%%%%%%%%%%%%%%%%%%%%%%%%%%%%%%%%%%%%%%%%%%%%%%%

\section{Introduction}

The entanglement between two parts of a large quantum system in a random pure state is typically close to maximal, as shown by Refs.~\cite{lubkin,lloyd,page,sen} for finite-dimensional systems; see also Ref.~\cite{hayden} for further generic properties of random bipartite states. This makes random states a useful reference for entanglement in many-body and complex systems, and raises the question of how the entanglement of a typical state changes when the measure is biased towards more or less entangled states. A statistical-mechanics answer was proposed for qubits in Refs.~\cite{facchi08,depasquale} (see also Refs.~\cite{nadal,nadal11,facchi2013}): the squared Schmidt coefficients of the state form a Coulomb gas on a simplex, with a Boltzmann weight built from an entanglement measure. The resulting phase diagram has three phases, which are maximally entangled, typical and separable, separated by transitions of different order. A review of these results and of related work on typical entanglement is given in Ref.~\cite{dahlsten}.

Continuous-variable systems, i.e.\ bosonic modes, are the natural setting for quantum information with light, and their pure Gaussian states are completely characterized by the symplectic spectrum of the reduced state, in terms of which the von Neumann entropy has a simple closed form \cite{serafini}. Since the Hilbert space is infinite dimensional and the energy is unbounded, a random-state ensemble requires an energy constraint. Invariant measures on multimode Gaussian states, including the ensemble generated by quadratic signal--idler Hamiltonians, were derived in Ref.~\cite{lupo}, following the thermodynamical measures on pure Gaussian states of Refs.~\cite{serafini07a,serafini07b}. 
Typical entanglement of bosonic Gaussian states generated by random passive Gaussian unitaries was studied in Ref.~\cite{fukuda}. It was shown that the symplectic spectrum of a subsystem concentrates around that of a thermal state with the same energy, provided that the subsystem is sufficiently small, with its number of modes growing at most as a small power of the total number of modes.
However, a statistical-mechanical approach in which the measure is reweighted by a Boltzmann factor depending on the entanglement entropy of the state itself, as done for qubits, has not been developed for these states. 

Here we define this model for the signal--idler ensemble with $n$ modes per subsystem and mean energy $E$ per subsystem, and we solve it at large $n$. 
The states of this ensemble have the form $(U_A\otimes U_B)\bigotimes_{k=1}^n|\psi_k\rangle$, where $|\psi_k\rangle$ is the two-mode squeezed vacuum of the $k$-th signal--idler pair, with reduced symplectic eigenvalue $\nu_k$, and $U_A$, $U_B$ are passive (photon-number preserving) Gaussian unitaries, i.e.\ linear interferometers, acting separately on the signal and on the idler modes. They have no local squeezing. Passive unitaries acting jointly on all the $2n$ modes are a different matter: applied to squeezed vacua they generate all pure Gaussian states, and therefore lead to the full manifold.
The partition function is an integral over the symplectic eigenvalues with the weight $\ee^{n\beta S}$, where $S$ is the von Neumann entropy, and it is controlled by two parameters: the inverse temperature $\beta$, and the dimensionless energy $\delta=(E-n)/(2n)$. 
In contrast with Ref.~\cite{fukuda}, which considers passive unitaries on all the modes and a small subsystem, here the ensemble is the signal--idler one and the two subsystems are balanced, $n_A=n_B=n$. Already at $\beta=0$ the symplectic spectrum does not concentrate: it follows the Marchenko--Pastur law, and the typical entanglement is lower than the thermal value by a finite entropy per mode. The bias then deforms this distribution and produces the phase transitions described below. We determine the equilibrium eigenvalue density, which is the solution of a singular integral equation, in all phases. Our main results are the following. For $\beta>0$ the density is supported on a single interval with soft edges, and it is obtained in closed form for every $\delta$ (Marchenko--Pastur at large $\delta$). The gap closes at $\beta_{c1}(\delta)=(3+\sqrt{9+16\delta})/(4\delta)$, where the free energy has a fourth-order singularity. For $\beta<0$ the density has a hard edge at the vacuum, and below $\beta_{c2}(\delta)\simeq-2-4/(9\delta)$ one eigenvalue detaches from the bulk, in a second-order transition whose location we also give exactly. Unlike for qubits, typical states are far from maximally entangled, and other relevant differences are pointed out.
Furthermore, for the invariant measure on the full manifold of pure Gaussian states we prove a closed formula for the integral over the local unitaries, valid for any number of modes. It gives the exact joint density of the symplectic eigenvalues at fixed energies, at finite $n$. We then analyze this ensemble at large $n$, where no eigenvalue detaches and only the gap-closing transition survives.

The paper is organized as follows. Section~\ref{sec:model} defines the model. Section~\ref{sec:onecut} solves the saddle-point problem for a one-cut density with soft edges, and Section~\ref{sec:mp} gives its large-energy limit. Negative temperatures are treated in Sections~\ref{sec:neg} and~\ref{sec:hard}, where the density has a hard edge and one eigenvalue detaches. Section~\ref{sec:fe} determines the free energy and the order of the transitions, Section~\ref{sec:full} presents the results for the full Gaussian manifold, Section~\ref{sec:cmp} compares them and those of the signal--idler ensemble with the qubit case, and Section~\ref{sec:conclusion} concludes. Appendix~\ref{app:int} collects elementary integrals, and Appendix~\ref{app:full} contains the derivations for the full Gaussian manifold.

%%%%%%%%%%%%%%%%%%%%%%%%%%%%%%%%%%%%%%%%%%%%%%%%%%%%%%%%%%%%%%

\section{Model}\label{sec:model}

We describe the statistical behavior of the bipartite entanglement of a continuous-variable quantum system made of $n_A+n_B$ bosonic modes, with $A$ and $B$ labeling the two parts. The system is in a pure state of the Hilbert space $\mathcal H=L^2(\mathbb R)^{\otimes(n_A+n_B)}$, and we assume $n_A=n_B=n$. All the entanglement-related properties of a pure Gaussian state of $n_A+n_B$ modes are uniquely determined by the vector of the $n_A$ symplectic eigenvalues $\vec\nu=\{\nu_h\}_{h=1,\dots,n_A}$, $\nu_h\in[1,\infty[$, of $\rho_A:=\mathrm{tr}_B|\psi\rangle\langle\psi|$. A measure of the bipartite entanglement between $A$ and $B$ is the von Neumann entropy \cite{serafini}
\begin{equation}
S(\vec\nu)=\sum_{1\le k\le n}\left[\frac{\nu_k+1}{2}\ln\frac{\nu_k+1}{2}-\frac{\nu_k-1}{2}\ln\frac{\nu_k-1}{2}\right].
\label{eq:Snu}
\end{equation}
Following the approach introduced for discrete-variable quantum systems \cite{facchi08,depasquale}, we define the partition function
\begin{equation}
Z(\beta,E):=C_E\int_{[1,\infty)^n}\dd\mu_E(\vec\nu)\,\ee^{+n\beta S(\vec\nu)},\qquad
C_E:=\Big[\int_{[1,\infty)^n}\dd\mu_E(\vec\nu)\Big]^{-1},
\label{eq:Z0}
\end{equation}
where $C_E$ is a normalization constant. In order to deal with the infinite-dimensional Hilbert space, an effective cutoff is imposed on the symplectic eigenvalues through the constrained measure
\begin{equation}
\dd\mu_E(\vec\nu):=\prod_{1\le h<k\le n}(\nu_h-\nu_k)^2\;\delta\Big(E-\sum_{1\le j\le n}\nu_j\Big)\,\dd^n\nu,
\label{eq:dmunu}
\end{equation}
that is, $\nu_k\in[1,E-(n-1)]$. Here $E$ is the mean energy of each subsystem, $E_A=E_B=E$ with $E_A:=\mathrm{Tr}\{\rho_{AB}(a^\dagger a+aa^\dagger)\}$ summed over the modes of $A$.

\bigskip

The measure \eqref{eq:dmunu} is Eq.~(56) of Ref.~\cite{lupo} (Theorem~4): it is the invariant measure of the submanifold of Gaussian states generated by quadratic Hamiltonians of signal--idler (parametric) form, i.e.\ the coherent states of $SU(n_A,n_B)$. On this submanifold the local unitaries are passive, the mean energy of each subsystem equals $\sum_k\nu_k$ (for $n_A=n_B$ both subsystems have the same energy), and the invariant measure contains the Vandermonde of the $\nu_k$, $\prod_{h<k}(\nu_h-\nu_k)^2\prod_j(\nu_j-1)^{n_B-n_A}$, whose last factor is $1$ for $n_A=n_B$. The invariant measure on the full manifold of Gaussian pure states (Theorem~1 of Ref.~\cite{lupo}) instead has $\prod_{h<k}(\nu_h^2-\nu_k^2)^2\prod_j\nu_j^2(\nu_j^2-1)^{n_B-n_A}$, and the energy constraints then involve the local degrees of freedom. All the results up to Section~\ref{sec:cmp} refer to the signal--idler ensemble \eqref{eq:dmunu}; the full Gaussian manifold is treated in Section~\ref{sec:full}, with derivations in Appendix~\ref{app:full}.

\bigskip

Define the rescaled eigenvalues
\begin{equation}
\lambda_k:=\frac{\nu_k-1}{E-n},\qquad\lambda_k\in[0,1],
\end{equation}
which live in the $(n-1)$-dimensional simplex $\Delta_{n-1}:=\{(\lambda_k)_{1\le k\le n}\,|\,0\le\lambda_k\le1,\ \sum_k\lambda_k=1\}$ (the analogue of the Schmidt simplex of $n$ qubits). The entropy \eqref{eq:Snu} and the measure \eqref{eq:dmunu} become
\begin{align}
S(\vec\lambda)&=\sum_{1\le k\le n}\left[\Big(\frac{E-n}2\lambda_k+1\Big)\ln\Big(\frac{E-n}2\lambda_k+1\Big)-\frac{E-n}2\lambda_k\ln\Big(\frac{E-n}2\lambda_k\Big)\right],
\label{eq:Slam}\\
\dd\mu(\vec\lambda)&=(E-n)^{n^2-1}\prod_{1\le h<k\le n}(\lambda_h-\lambda_k)^2\;\delta\Big(1-\sum_{1\le j\le n}\lambda_j\Big)\dd^n\lambda .
\label{eq:dmulam}
\end{align}
Introducing the parameter
\begin{equation}
\delta:=\frac{E-n}{2n}
\end{equation}
the entropy \eqref{eq:Slam} can be written as
\begin{equation}
S(\vec\lambda)=n\ln(n\delta)+n\delta\Big[S_{\rm qubit}(\vec\lambda)-S_{\rm qubit}\Big(\vec\lambda+\frac{\vec u}{n\delta}\Big)\Big],
\label{eq:SVN}
\end{equation}
where $\vec u:=(1,\dots,1)$ and $S_{\rm qubit}(\vec\lambda):=-\sum_{1\le k\le n}\lambda_k\ln\lambda_k$ is the von Neumann entropy of a system of $n$ qubits with Schmidt coefficients $\lambda_k$.

\bigskip

In terms of the rescaled eigenvalues, the maximally entangled and the separable states correspond to
\begin{itemize}
\item maximally entangled states: $\lambda_k=1/n$ for all $k=1,\dots,n$;
\item separable states: $\lambda_1=1$, $\lambda_k=0$ for $k=2,\dots,n$;
\end{itemize}
and they are associated with the maximum and the minimum of the entropy of the Gaussian system,
\begin{align}
S_{\max}&=n\big[(\delta+1)\ln(\delta+1)-\delta\ln\delta\big]=O(n),\\
S_{\min}&=\ln n+n\Big[\Big(\delta+\frac1n\Big)\ln\Big(\delta+\frac1n\Big)-\delta\ln\delta\Big]=1+\ln n+\ln\delta+O(1/n)=O(\ln n).
\end{align}

\bigskip

Using $S_{\max}$ and \eqref{eq:SVN}, we introduce the function
\begin{equation}
h(\vec\lambda):=\frac{S_{\max}-S(\vec\lambda)}{n}
=(\delta+1)\ln\Big(1+\frac1\delta\Big)-\frac\delta n\sum_{k}\Big[\Big(n\lambda_k+\frac1\delta\Big)\ln\Big(n\lambda_k+\frac1\delta\Big)-n\lambda_k\ln(n\lambda_k)\Big],
\label{eq:h}
\end{equation}
which represents the energy density of the statistical model and has range $0\le h\le O(1)$.

\bigskip

Since $S=S_{\max}-nh$, the weight $\ee^{+n\beta S}$ in \eqref{eq:Z0} equals $\ee^{-\beta n^2h}$ up to a constant, which cancels in the normalization. Using \eqref{eq:dmulam}, the partition function becomes
\begin{equation}
Z\propto\int_{\Delta_{n-1}}\ee^{-\beta n^2 h(\vec\lambda)}\prod_{j<k}(\lambda_j-\lambda_k)^2\,\delta\Big(1-\sum_j\lambda_j\Big)\dd^n\lambda .
\label{eq:Z}
\end{equation}
Introducing a Lagrange multiplier $\xi$ for the constraint, the effective action reads
\begin{equation}
V(\vec\lambda,\xi):=\beta h(\vec\lambda)-\frac{2}{n^2}\sum_{1\le j<k\le n}\ln|\lambda_j-\lambda_k|+i\xi\Big(\sum_k\lambda_k-1\Big).
\end{equation}

\bigskip

At large $n$ the integral \eqref{eq:Z} is evaluated by the saddle-point method. We therefore minimize the action, i.e.\ we look for the stationary point of $V(\vec\lambda,\xi)$ with respect to both the eigenvalues $\lambda_k$ and the multiplier $\xi$; the minimum of $\beta h-\frac2{n^2}\sum_{j<k}\ln|\lambda_j-\lambda_k|$ on the simplex then gives the leading behavior $-n^{-2}\ln Z$, up to additive constants.

With $\partial h/\partial\lambda_k=-\delta\ln\big(1+\tfrac1{n\delta\lambda_k}\big)$ the saddle-point equations read
\begin{equation}
\sum_k\lambda_k=1,\qquad
-\beta\delta\ln\Big(1+\frac1{n\delta\lambda_k}\Big)+\frac2{n^2}\sum_{j\ne k}\frac1{\lambda_j-\lambda_k}+i\xi=0 .
\end{equation}
Let $x_k:=n\lambda_k$ and let $\rho(x):=\frac1n\sum_k\delta(x-x_k)$ be the empirical density, and $\langle f\rangle_\rho:=\int_0^\infty f(x)\rho(x)\,\dd x$ the corresponding average. In the limit $n\to\infty$,
\begin{equation}
\int_0^\infty\rho(x)\,\dd x=1,\qquad\int_0^\infty x\rho(x)\,\dd x=1,\qquad
2\,\PV\!\!\int_0^\infty\frac{\rho(y)}{y-x}\,\dd y=\beta\delta\ln\Big(1+\frac1{\delta x}\Big)-i\xi .
\label{eq:sie}
\end{equation}
It is convenient to put $\gamma:=i\xi$ and
\begin{equation}
W(x):=\gamma-\beta\delta\ln\Big(1+\frac1{\delta x}\Big),
\qquad\text{so that}\qquad
\PV\!\!\int_0^\infty\frac{\rho(y)}{x-y}\,\dd y=\tfrac12W(x).
\label{eq:sie2}
\end{equation}
Since the left-hand side is real, $\gamma$ is real, i.e.\ $\xi$ is purely imaginary.

In Eqs.\eqref{eq:sie}, \eqref{eq:sie2} and in the following $\PV\!\!\int$ denotes the Cauchy principal value. All the other integrals are ordinary (possibly improper) integrals: in particular, those containing the divided difference $[W(x)-W(y)]/(x-y)$ have an integrable integrand at $y=x$, and the double integrals of $\ln|x-y|$ converge absolutely.

%%%%%%%%%%%%%%%%%%%%%%%%%%%%%%%%%%%%%%%%%%%%%%%%%%%%%%%%%%%%%%%

\section{Solution for a one-cut density with soft edges}\label{sec:onecut}

Let us consider $[a,b]$ with $0\le a<b$ and write
\begin{equation}
s(y):=\sqrt{(b-y)(y-a)},\qquad m:=\frac{a+b}2,\qquad r:=\frac{b-a}2,\qquad
M_k:=\int_a^b\frac{y^kW(y)}{s(y)}\,\dd y .
\end{equation}

\begin{proposition}\label{prop:onecut}
Let $\rho$ be a density supported on $[a,b]$ with $0\le a<b$, vanishing as a square root at both edges, which solves $2\,\PV\!\!\int_a^b\rho(y)\,\dd y/(x-y)=W(x)$ on $[a,b]$ with $\int\rho=1$ and $\langle x\rangle_\rho=1$. Then $\rho$ is given by 
\begin{equation}
\rho(x)=\frac{s(x)}{2\pi^2}\int_a^b\frac{W(x)-W(y)}{x-y}\,\frac{\dd y}{s(y)} .
\label{eq:rho}
\end{equation}
with $(a,b,\gamma)$ satisfying conditions
\begin{align}
\text{(C1)}\quad & M_0=0,\label{eq:C1}\\
\text{(C2)}\quad & \frac{M_1}{2\pi}=1,\label{eq:C2}\\
\text{(C3)}\quad & \frac{M_2}{2\pi}=1+\frac{a+b}2 .\label{eq:C3}
\end{align}
In closed form they read
\begin{align}
&\gamma=2\beta\delta\,\ln\frac{\sqrt{a+\varepsilon}+\sqrt{b+\varepsilon}}{\sqrt a+\sqrt b},
\label{eq:C1closed}\\
&\gamma\,m-\beta\delta\Big\{m\ln\frac{m+\varepsilon+\sigma_\varepsilon}{m+\sigma_0}+\varepsilon-\sigma_\varepsilon+\sigma_0\Big\}=2 ,
\label{eq:C2closed}\\
&\gamma\Big(m^2+\frac{r^2}2\Big)-\beta\delta\Big\{\Big(m^2+\frac{r^2}2\Big)\ln\frac{m+\varepsilon+\sigma_\varepsilon}{m+\sigma_0}+2mr^2\Big[\frac1{m+\varepsilon+\sigma_\varepsilon}-\frac1{m+\sigma_0}\Big]\nonumber\\
&\hspace{1.9cm}-\frac{r^4}4\Big[\frac1{(m+\varepsilon+\sigma_\varepsilon)^2}-\frac1{(m+\sigma_0)^2}\Big]\Big\}=2(1+m),
\label{eq:C3closed}
\end{align}
\end{proposition}

\begin{proof}
Consider the resolvent $G(z):=\int_a^b\rho(y)/(z-y)\,\dd y$. On the cut $[a,b]$, i.e.\ the support of $\rho$ on the real axis, where $G$ is not analytic, $G(x\pm i0)=\PV\!\!\int_a^b\rho(y)\,\dd y/(x-y)\mp i\pi\rho(x)=\tfrac12W(x)\mp i\pi\rho(x)$. The function $F(z):=G(z)/\sqrt{(z-a)(z-b)}$ has a discontinuity $W(x)/(i\,s(x))$ across the cut, and $F(z)=O(z^{-2})$ at infinity, because $G(z)\sim1/z$. Hence
\begin{equation}
G(z)=\frac{\sqrt{(z-a)(z-b)}}{2\pi}\int_a^b\frac{W(y)}{(z-y)\,s(y)}\,\dd y,
\label{eq:G}
\end{equation}
To obtain \eqref{eq:rho}, we evaluate \eqref{eq:G} as $z$ approaches a point $x\in(a,b)$ from above. With the branch for which $\sqrt{(z-a)(z-b)}\simeq z$ at infinity, one has $\sqrt{(z-a)(z-b)}\to i\,s(x)$, while the Sokhotski--Plemelj formula gives
\begin{equation}
\int_a^b\frac{W(y)}{(z-y)\,s(y)}\,\dd y\;\to\;\PV\!\!\int_a^b\frac{W(y)}{(x-y)\,s(y)}\,\dd y-i\pi\,\frac{W(x)}{s(x)} .
\end{equation}
Therefore
\begin{equation}
G(x+i0)=\frac{W(x)}2+\frac{i\,s(x)}{2\pi}\,\PV\!\!\int_a^b\frac{W(y)}{(x-y)\,s(y)}\,\dd y .
\end{equation}
Comparison with $G(x+i0)=\frac12W(x)-i\pi\rho(x)$ shows that
\begin{equation}
\rho(x)=-\frac{s(x)}{2\pi^2}\,\PV\!\!\int_a^b\frac{W(y)}{(x-y)\,s(y)}\,\dd y .
\end{equation}
Finally, for every $x\in(a,b)$ one has the identity $\PV\!\!\int_a^b\dd y/[(x-y)\,s(y)]=0$. We may then add $W(x)$ times this vanishing integral, which replaces $-W(y)$ by $W(x)-W(y)$ in the numerator and gives \eqref{eq:rho}. The integrand is now regular at $y=x$, so that no principal value is needed. Equation \eqref{eq:rho} is the form of the Tricomi inversion formula for this problem \cite{tricomi}.

Expanding \eqref{eq:G} at large $z$, and using $\sqrt{(z-a)(z-b)}=z-m-r^2/(2z)+O(z^{-2})$, one finds
$G(z)=\frac{M_0}{2\pi}+\frac{M_1}{2\pi z}+\frac{M_2-mM_1}{2\pi z^2}+\dots$.
The requirements $G(z)\sim1/z+\langle x\rangle_\rho/z^2$ with $\langle x\rangle_\rho=1$ give the three conditions
\eqref{eq:C1}, \eqref{eq:C2}, \eqref{eq:C3} that determine $(a,b,\gamma)$. 

With $\varepsilon:=1/\delta$, $\sigma_\varepsilon:=\sqrt{(a+\varepsilon)(b+\varepsilon)}$ and $\sigma_0:=\sqrt{ab}$, and noting that $\ln(1+1/(\delta y))=\ln(y+\varepsilon)-\ln y$, the moments $M_k$ reduce to elementary integrals, which are listed in Appendix~\ref{app:int}. The three conditions then take the closed form of Eqs.\eqref{eq:C1closed}, \eqref{eq:C2closed}, \eqref{eq:C3closed}. They are three algebraic equations for $(a,b,\gamma)$ at given $(\beta,\delta)$.
\end{proof}

\begin{remark}
The resolvent construction \eqref{eq:G}, the conditions (C1)--(C3) and the closed forms \eqref{eq:C1closed}--\eqref{eq:C3closed} are algebraic statements that make sense for any $\beta$. They describe, however, a density supported on $[a,b]$ with $a>0$ and soft edges, and such a density exists only for $\beta>0$, more precisely for $\beta>\beta_{c1}(\delta)$ (Section~\ref{sec:fe}). The reason is that in \eqref{eq:rho} the divided difference $[W(x)-W(y)]/(x-y)$ has the sign of $W'(y)=\beta\delta/\big(y(\delta y+1)\big)$, i.e.\ the sign of $\beta$, so that $\rho$ has the sign of $\beta$ on $(a,b)$: it is negative for $\beta<0$ and vanishes identically for $\beta=0$. For $\beta<0$ the equation C1 also gives $\gamma<0$, but no admissible solution follows. For $0<\beta\le\beta_{c1}(\delta)$ the soft-edge solution ceases to exist because $a$ reaches $0$ at $\beta_{c1}$. In all these cases the equilibrium density has a hard edge at $x=0$ and is given by the conditions of Section~\ref{sec:hard}, which are valid for $\beta\le\beta_{c1}$ down to the detachment threshold $\beta_{c2}$.
\end{remark}

%%%%%%%%%%%%%%%%%%%%%%%%%%%%%%%%%%%%%%%%%%%%%%%%%%%%%%%%%%%%%%

\section{Large energy: the Marchenko--Pastur law}\label{sec:mp}

\begin{proposition}\label{prop:mp}
For $\delta\to\infty$ and $\beta>0$, with $\beta\delta\ln(1+1/(\delta y))$ replaced by $\beta/y$, the solution of Proposition~\ref{prop:onecut} is
\begin{equation}
\gamma=1+\beta,\qquad a,b=\frac{(\sqrt{1+\beta}\mp1)^2}{1+\beta},\qquad
\rho(x)=\frac{1+\beta}{2\pi x}\sqrt{(b-x)(x-a)} ,
\end{equation}
the Marchenko--Pastur law. It has the following properties.
\begin{itemize}
\item For every $\beta>0$ the density is gapped: $a>0$ and $\rho\sim\sqrt{\cdot}$ at both edges.
\item For $\beta\to\infty$ the support shrinks, $b-a=4/\sqrt{1+\beta}\to0$ around $x=1$ (maximal entanglement), and the rescaled density tends to a semicircle.
\item For $\beta\to0^+$, $a\simeq\beta^2/4\to0$ and $\rho(x)\to\frac1{2\pi}\sqrt{(4-x)/x}$, the Marchenko--Pastur law at $\beta=0$ (the Hilbert--Schmidt-like point), with a hard edge at $x=0$.
\end{itemize}
\end{proposition}

\begin{proof}
For $\delta\to\infty$, it is $\beta\delta\ln\big(1+\tfrac1{\delta y}\big)\to\beta/y$, so $W(y)=\gamma-\beta/y$ and $M_0=\pi(\gamma-\beta/\sigma_0)$, $M_1=\pi(\gamma m-\beta)$, $M_2=\pi[\gamma(m^2+r^2/2)-\beta m]$. Conditions (C1)--(C3) then read
\begin{equation}
\gamma\sqrt{ab}=\beta,\qquad\gamma\,\frac{a+b}2=2+\beta,\qquad\gamma\,(b-a)^2=16 .
\end{equation}
Since $ab=m^2-r^2$, eliminating $m$ and $r$ gives $\beta^2=(2+\beta)^2-4\gamma$, so
\begin{equation}
\gamma=1+\beta,\qquad
a,b=\frac{\big(\sqrt{1+\beta}\mp1\big)^2}{1+\beta},\qquad
\xi=-i(1+\beta).
\end{equation}
Equation \eqref{eq:rho} with $W(y)=\gamma-\beta/y$ gives $(W(x)-W(y))/(x-y)=\beta/(xy)$ and $\int_a^b\dd y/(y\,s(y))=\pi/\sqrt{ab}$, hence
\begin{equation}\label{eq:rhoMP}
\rho(x)=\frac{\beta}{2\pi\sqrt{ab}}\,\frac{s(x)}{x}=\frac{1+\beta}{2\pi x}\sqrt{(b-x)(x-a)} .
\end{equation}
This is the Marchenko--Pastur law \cite{marchenko}. It is the equilibrium measure of the Laguerre ensemble $\prod_kx_k^{\beta n}$ with fixed trace, as expected since $h\simeq-\frac1n\sum_k\ln x_k+\text{const}$ at large $\delta$.
The properties follow by inspection.
\end{proof}

\begin{remark}
The solution \eqref{eq:rhoMP} holds only for $\beta>0$, and in the large-$\delta$ approximation, which replaces $\beta\delta\ln(1+1/(\delta y))$ by $\beta/y$ and therefore requires $a\gg1/\delta$, only for $\beta\gg2\delta^{-1/2}$. For $-1<\beta<0$ the expressions for $a,b$ still give real numbers with $a>0$, but they solve only the squared form of the conditions: the relation $\gamma\sqrt{ab}=\beta$ is violated, because $\gamma>0$ while $\beta<0$, and the corresponding density is negative (Section~\ref{sec:onecut}). For $\beta\le0$ the correct large-$\delta$ solution is the hard-edge one of Section~\ref{sec:hard}. In the crossover region $\beta\sim\delta^{-1/2}$, where the gap closes, the large-$\delta$ form is not sufficient and one has to use the full logarithmic form, i.e.\ the three closed-form conditions \eqref{eq:C1closed}--\eqref{eq:C3closed}, which hold for any $\delta$. The result is in Section~\ref{sec:fe}: at finite $\delta$ the gap closes at a positive $\beta_{c1}(\delta)$.
\end{remark}

%%%%%%%%%%%%%%%%%%%%%%%%%%%%%%%%%%%%%%%%%%%%%%%%%%%%%%%%%%%%%%

\section{Negative temperatures: reduction to a sea plus one eigenvalue}\label{sec:neg}

For $\beta\to-\infty$ the typical states are close to separable states. Write
\begin{equation}\label{eq:config}
\lambda_1=\mu,\qquad\lambda_k=(1-\mu)\frac{x_k}{n}\ (k\ge2),\qquad\sum_{k\ge2}x_k=n .
\end{equation}

\begin{proposition}\label{prop:sea}
For configurations of the form \eqref{eq:config} the energy density is given by 
\begin{equation}
h(\mu,\vec x)=h_0-\frac{n-1}n\ln(1-\mu)-\Big(\delta\mu+\frac1n\Big)\ln\Big(1+\frac1{n\delta\mu}\Big)-\frac1n\ln(n\mu)+(1-\mu)h_{\rm sea}(\mu,\delta;\vec x),
\label{eq:hsea}
\end{equation}
where
\begin{equation}
h_{\rm sea}:=-\frac\delta n\sum_{k\ge2}\Big[\Big(x_k+\frac1{(1-\mu)\delta}\Big)\ln\Big(x_k+\frac1{(1-\mu)\delta}\Big)-x_k\ln x_k\Big].
\label{eq:hseadef}
\end{equation}
At order $n^2$ the weight factorizes: the sea is the problem of Sections~\ref{sec:onecut}--\ref{sec:mp} with $\delta\to\delta':=(1-\mu)\delta$ and the same $\beta$, while the isolated eigenvalue contributes the explicit factor 
\begin{equation}\label{eq:1eigen}
\exp\big[n^2(1+\beta)\ln(1-\mu)\big].
\end{equation}
\end{proposition}

\begin{proof}
Let $\varepsilon:=1/\delta$ and $\varphi_\varepsilon(y):=(y+\varepsilon)\ln(y+\varepsilon)-y\ln y$. By \eqref{eq:h}, $h=h_0-\frac\delta n\sum_k\varphi_\varepsilon(n\lambda_k)$ with $h_0:=(\delta+1)\ln(1+1/\delta)$. For $c>0$ a direct expansion gives the scaling identity $\varphi_\varepsilon(cy)=\varepsilon\ln c+c\,\varphi_{\varepsilon/c}(y)$. For $k\ge2$ one has $n\lambda_k=(1-\mu)x_k$, so with $c:=1-\mu$ and $\delta':=(1-\mu)\delta$ (hence $\varepsilon/c=1/\delta'$) and using $\delta\varepsilon=1$, the $n-1$ terms of the sea give
\begin{equation}
-\frac\delta n\sum_{k\ge2}\varphi_\varepsilon\big((1-\mu)x_k\big)=-\frac{n-1}n\ln(1-\mu)-\frac{\delta'}n\sum_{k\ge2}\varphi_{1/\delta'}(x_k).
\end{equation}
For $k=1$, writing $\varphi_\varepsilon(y)=y\ln(1+\varepsilon/y)+\varepsilon\ln(y+\varepsilon)$ with $y=n\mu$ gives
$-\frac\delta n\varphi_\varepsilon(n\mu)=-\big(\delta\mu+\frac1n\big)\ln\big(1+\frac1{n\delta\mu}\big)-\frac1n\ln(n\mu)$. Collecting the terms,
\begin{equation}
h(\mu,\vec x)=h_0-\frac{n-1}n\ln(1-\mu)-\Big(\delta\mu+\frac1n\Big)\ln\Big(1+\frac1{n\delta\mu}\Big)-\frac1n\ln(n\mu)+(1-\mu)h_{\rm sea}(\mu,\delta;\vec x),
\end{equation}
with $h_{\rm sea}$ the energy density of the sea of the $n-1$ eigenvalues, defined as \eqref{eq:hseadef}.

With $\delta'=(1-\mu)\delta$ one has $(1-\mu)h_{\rm sea}=\tilde h(\delta';\vec x)$, where
\begin{equation}
\tilde h(\delta';\vec x):=-\frac{\delta'}n\sum_{k\ge2}\Big[\Big(x_k+\frac1{\delta'}\Big)\ln\Big(x_k+\frac1{\delta'}\Big)-x_k\ln x_k\Big],
\end{equation}
which is the same functional as in Section~\ref{sec:model} up to constants. Moreover
\begin{equation}
\prod_{2\le j<k}(\lambda_j-\lambda_k)^2=\Big(\frac{1-\mu}n\Big)^{(n-1)(n-2)}\prod_{2\le j<k}(x_j-x_k)^2 .
\end{equation}
Hence the sea is the problem of Sections~\ref{sec:onecut}--\ref{sec:mp} with the replacement $\delta\to\delta'=(1-\mu)\delta$ and the same $\beta$, while the isolated eigenvalue contributes, at order $n^2$, the explicit factor
$\exp\big[n^2(1+\beta)\ln(1-\mu)\big]$.

It has two sources. The weight $\ee^{-\beta n^2h}$ contains, through the term $-\frac{n-1}n\ln(1-\mu)$ of \eqref{eq:hsea}, the factor $\ee^{\beta n(n-1)\ln(1-\mu)}\simeq\ee^{\beta n^2\ln(1-\mu)}$. The Vandermonde rescaling above contributes $(1-\mu)^{(n-1)(n-2)}\simeq\ee^{n^2\ln(1-\mu)}$. The factors $\prod_{k\ge2}(\mu-\lambda_k)^2$ coupling the isolated eigenvalue to the sea, and the remaining terms of \eqref{eq:hsea}, contribute only $O(n\ln n)$ to the exponent. This is in addition to the dependence on $\mu$ through $\delta'$.
\end{proof}

The sea can be treated in two equivalent ways, which we compare in Section~\ref{sec:hard}, after introducing the corresponding action.

%%%%%%%%%%%%%%%%%%%%%%%%%%%%%%%%%%%%%%%%%%%%%%%%%%%%%%%%%%%%%%%

\section{Hard-edge phase and detachment of one eigenvalue}\label{sec:hard}

This section solves the saddle-point problem when the equilibrium density touches the wall $x=0$, which corresponds to the vacuum $\nu=1$. We derive the hard-edge solution in closed parametric form and show that, for $\beta<-2$, the family of solutions has a fold. The condition that the Lagrange multiplier of the mean constraint vanishes then determines the threshold $\beta_{c2}$ at which one eigenvalue detaches from the bulk, and the detached fraction $\mu$.

\subsection{Formulation}

Let $\varepsilon:=1/\delta$ and $\phi(x):=(x+\varepsilon)\ln(x+\varepsilon)-x\ln x$, so that $\phi'(x)=\ln(1+\varepsilon/x)$. In the scaling $x_k=n\lambda_k$ the exponent of the partition function \eqref{eq:Z} is $-n^2\mathcal A[\rho]$ with
\begin{equation}\label{eq:calArho}
\mathcal A[\rho]:=\int_0^\infty \mathsf U(x)\rho(x)\,\dd x-\iint_{[0,\infty)^2}\ln|x-y|\,\rho(x)\rho(y)\,\dd x\,\dd y,\qquad \mathsf U(x):=-\beta\delta\,\phi(x),
\end{equation}
up to additive constants. The saddle point is \eqref{eq:sie2} with $W=\gamma+\mathsf U'$, where $\mathsf U'=\dd \mathsf U/\dd x$. For $\beta<0$ the potential $\mathsf U$ is increasing, concave and finite at the origin, with $\mathsf U(0)=-|\beta|\ln\delta$ and $\mathsf U'(x)=|\beta|\delta\ln(1+1/(\delta x))$. It therefore attracts the eigenvalues towards the wall $x=0$, i.e.\ towards $\nu=1$, which is a hard constraint of the model.

\bigskip

Suppose one eigenvalue sits at $x_1=n\mu$ with $\mu=O(1)$. Its own contribution to $nE$ is $O(\ln n)$, and so is its interaction with the other eigenvalues. At order $n^2$ the only effect is that the remaining $n-1$ eigenvalues (the sea) have mean $t:=1-\mu$ instead of $1$. Define
\begin{equation}
\mathcal A_*(t):=\min\Big\{\mathcal A[\rho]:\ \rho\ge0,\ \int_0^\infty\rho(x)\,\dd x=1,\ \int_0^\infty x\rho(x)\,\dd x=t\Big\}.
\end{equation}
Since mass of order $1/n$ at distance of order $n$ carries a finite part of the trace at no cost at order $n^2$, the free energy at total mean $1$ is $\min_{t\le1}\mathcal A_*(t)$. The Lagrange multiplier $\gamma$ of the mean constraint obeys the envelope relation
\begin{equation}
\frac{\dd \mathcal A_*}{\dd t}=-\gamma(t),\qquad \mathcal A_*(t)-\mathcal A_*(1)=\int_t^1\gamma(t')\,\dd t' .
\label{eq:envelope}
\end{equation}
A detached eigenvalue is therefore favored exactly when $\gamma<0$ on part of $(t,1)$; in that case the optimal sea mean $t_0<1$ is the root of $\gamma(t_0)=0$ (computed in Sec.\ref{sec:fold}).

\begin{remark}
Proposition~\ref{prop:sea} describes the sea in the variables $x$, of unit mean, with the rescaled parameter $\delta'=t\delta$, $t=1-\mu$. Equivalently, one can use the variables $x'=tx$, of mean $t$, at the original $\delta$. Denoting by $\rho'$ the density of $x'$, and by $\mathcal A_{\delta'}$ the action \eqref{eq:calArho} with $\delta$ replaced by $\delta'$, the scaling identity $\varphi_\varepsilon(tx)=\varepsilon\ln t+t\,\varphi_{\varepsilon/t}(x)$ gives
\begin{equation}
\mathcal A[\rho']=-(1+\beta)\ln t+\mathcal A_{\delta'}[\rho].
\end{equation}
The first term reproduces the factor \eqref{eq:1eigen}. Hence minimizing over $\mu$ in the first description is the same as minimizing $\mathcal A_*(t)$ over $t\le1$. We use the second one, because for $\beta<0$ the large-$\delta$ approximation of the sea is not reliable: it gives $\mathsf U(x)\propto-\beta\ln x$, so that only the factor \eqref{eq:1eigen} depends on $\mu$, and it would predict detachment at $\beta=-1$. In fact the sea accumulates at $x\lesssim1/\delta'$, where this approximation fails, and the exact treatment below gives a threshold close to $\beta=-2$.
\end{remark}

%%%%%%%%

\subsection{Hard-edge solution}\label{sec:hardedge}

\begin{proposition}\label{prop:hard}
Let $\rho$ be a density supported on $[0,b]$, with a hard edge at $0$ and vanishing as a square root at $b$, which solves $2\,\PV\!\!\int_0^b\rho(y)\,\dd y/(x-y)=W(x)$ on $(0,b)$, i.e.\ Eq.~\eqref{eq:sie2}, with $\int\rho=1$ and $\langle x\rangle_\rho=t$. Then $\rho$ is given by
\begin{equation}\label{eq:densityHE}
\rho(x)=\frac1{2\pi^2}\sqrt{\frac{b-x}{x}}\left[\pi W(x)+\int_0^b\frac{W(x)-W(y)}{x-y}\sqrt{\frac y{b-y}}\,\dd y\right],
\end{equation}
with $(b,\gamma)$ satisfying the conditions
\begin{align}
\text{(H1)}\quad&\int_0^b\sqrt{\frac y{b-y}}\,W(y)\,\dd y=2\pi,
\label{eq:H1}\\
\text{(H2)}\quad&\frac1{2\pi}\int_0^b y\sqrt{\frac y{b-y}}\,W(y)\,\dd y=t+\frac b2.
\label{eq:H2}
\end{align}
In closed form they read
\begin{align}
&\frac{\gamma b}2-\beta\delta\,\ell_0=2,  & \qquad
\ell_0&:=\varepsilon-\sqrt{\varepsilon(\varepsilon+b)}+b\,\vartheta,
\label{eq:H1closed}\\
&\frac3{16}\gamma b^2-\frac{\beta\delta}2\,\ell_1=t+\frac b2, & \qquad 
\ell_1&:=\frac{b\varepsilon}2-\frac{\varepsilon^2}2+2b^2\Big(\frac{\sinh4\vartheta}{32}-\frac{\sinh2\vartheta}4+\frac{3\vartheta}8\Big),
\label{eq:H2closed}
\end{align}
where $\vartheta:=\operatorname{arcsinh}\sqrt{\varepsilon/b}$ and $\varepsilon:=1/\delta$.

Conditions \eqref{eq:H1closed}, \eqref{eq:H2closed} are linear in $\gamma$, and for each $(\beta,\delta)$ the solutions form a one-parameter family labelled by $b$. Near the origin $\rho(x)\simeq K/\sqrt x$, with $K:=\sqrt b\,J_0/(2\pi^2)$ and
\begin{equation}
J_0:=\int_0^b\frac{W(y)\,\dd y}{\sqrt{y(b-y)}}=\pi\,(\gamma-2\beta\delta\,\vartheta),
\end{equation}
so that the hard edge is admissible only if $J_0\ge0$.
\end{proposition}

\begin{proof}
Repeating the argument of Section~\ref{sec:onecut} with the function $F(z)=G(z)/\sqrt{(z-b)/z}$ gives
\begin{equation}
G(z)=\frac1{2\pi}\sqrt{\frac{z-b}{z}}\int_0^b\sqrt{\frac y{b-y}}\;\frac{W(y)}{z-y}\,\dd y.
\end{equation}
Its discontinuity across the cut gives the density \eqref{eq:densityHE}, and the large-$z$ behavior $G(z)\simeq1/z+t/z^2$ gives \eqref{eq:H1} and \eqref{eq:H2}, which replace (C1)--(C3), with (C1) dropped. At $J_0=0$ the solution joins the soft-edge one with $a=0$.

\bigskip

Define, with the substitution $y=b\sin^2\theta$,
\begin{equation}
L_k(b):=\int_0^b y^k\sqrt{\frac y{b-y}}\ln\Big(1+\frac1{\delta y}\Big)\dd y=2b^{k+1}\int_0^{\pi/2}\sin^{2k+2}\theta\,\ln\Big(1+\frac1{\delta b\sin^2\theta}\Big)\dd\theta .
\end{equation}
Using $\int_0^b\sqrt{y/(b-y)}\,\dd y=\pi b/2$ and $\int_0^by\sqrt{y/(b-y)}\,\dd y=3\pi b^2/8$, (H1) and (H2) are linear in $\gamma$ and give
\begin{equation}
\gamma(b)=\frac{2\pi+\beta\delta L_0(b)}{\pi b/2},\qquad
t(b)=\frac{3b^2}{16}\gamma(b)-\frac{\beta\delta}{2\pi}L_1(b)-\frac b2 .
\label{eq:param}
\end{equation}
The integrals are elementary, $L_0=\pi\ell_0$ and $L_1=\pi\ell_1$: this follows from $\partial_\varepsilon\ell_0=1-\sqrt{\varepsilon/(\varepsilon+b)}$ and, for $L_1$, from the substitution $\varepsilon=b\sinh^2\vartheta$. Then \eqref{eq:param} is equivalent to \eqref{eq:H1closed}--\eqref{eq:H2closed}.
\end{proof}

\begin{remark}
For large $\delta$ one has $\beta\delta \ln(1+1/(\delta y))\to \beta/y$, as in Sec.\ref{sec:mp}, so $W(y)=\gamma-\beta/y$, and one finds $\int_0^b\!\dd y/\sqrt{y(b-y)}=\pi$ and
\begin{equation}
b=\frac{8t}{2+\beta},\qquad\gamma=\frac{(2+\beta)^2}{4t},\qquad G(z)=\tfrac12\Big[\gamma-\frac\beta z-\gamma\sqrt{\tfrac{z-b}{z}}\Big].
\end{equation}
At $t=1$ and $\beta=0$ this is the Marchenko--Pastur law with $a=0$, $b=4$, $\gamma=1$. For $\beta<0$ the pole $-\beta/(2z)$ means that a fraction $|\beta|/2$ of the eigenvalues condenses at $x\lesssim1/\delta$; the continuous part has mass $1+\beta/2$. The logarithmic approximation cannot resolve this condensate, which is why the finite-$\delta$ family \eqref{eq:param} is needed. The large-$\delta$ width $b$ diverges at $\beta=-2$.
\end{remark}

%%%%%%%%%

\subsection{Existence, fold and the detachment}\label{sec:fold}

The solutions of Section~\ref{sec:hard} form a one-parameter family labelled by the right edge $b$, along which the sea mean $t(b)$ varies. At fixed $\beta<-2$, $t(b)$ is not monotonic: it increases up to a maximum $t_{\max}$ at some $b^*$ and then decreases. A \emph{fold} is such a turning point of the family: the curve of solutions in the $(b,t)$ plane turns back at $b^*$, so that for every $t<t_{\max}$ there are two solutions, one on each side of $b^*$, and for $t>t_{\max}$ there is none. We determine the fold exactly, and use it to decide when an eigenvalue detaches.

\begin{proposition}\label{prop:fold}
Let $\varepsilon=1/\delta$ and $\eta:=|\beta|-2$. 
\begin{enumerate}
\item[(i)] For every $\beta$, $t(b)$ is given in closed form by
\begin{equation}
t(b)=\frac{(2+\beta)\,b}8+\frac\beta4\Big[\varepsilon-\sqrt{\varepsilon(b+\varepsilon)}\Big].
\label{eq:tclosed}
\end{equation}
\item[(ii)] For $\beta\ge-2$, $t$ is increasing and unbounded. For $\beta<-2$, $t$ has a unique maximum, at $b^*=4\varepsilon(|\beta|-1)/(|\beta|-2)^2$, with $t_{\max}=\varepsilon/(2|\beta+2|)$, for every $\delta$.
\item[(iii)] For $\beta<-2$ the stationarity condition $\gamma=0$ has a unique solution $b_0$, which lies on the physical branch, i.e.\ the part $b\le b^*$ of the family on which the density is non-negative: $b_0<b^*$; hence $t_0:=t(b_0)<t_{\max}$, and $t_0/\varepsilon$ and $t_0/t_{\max}$ depend on $\beta$ only.
\item[(iv)] As $\eta\to0^+$, $t_0=\varepsilon\big[\frac4{9\eta}-\frac1{18}+O(\eta)\big]$ and $t_0/t_{\max}=\frac89-\frac\eta9+O(\eta^2)$. Consequently $\beta_{c2}(\delta)=-2-\frac4{9\delta}\big(1-\frac1{18\delta}+O(\delta^{-2})\big)$, and at fixed $x:=-\delta(\beta+2)>\frac49$ the detached fraction is $\mu=1-\frac4{9x}+O(\delta^{-1})$.
\end{enumerate}
\end{proposition}

\begin{proof} \emph{(i)}
Eliminating $\gamma$ in \eqref{eq:param} gives $t(b)=\frac b4+\frac{\beta\delta}{8\pi}\big[3bL_0(b)-4L_1(b)\big]$. The function $y\mapsto2y^{3/2}\sqrt{b-y}$ is a primitive of $\sqrt{y/(b-y)}\,(3b-4y)$ and vanishes at $y=0$ and $y=b$. Since $\frac{\dd}{\dd y}\ln\big(1+\frac1{\delta y}\big)=-\frac1{y(1+\delta y)}$, an integration by parts gives
\begin{equation}
3bL_0-4L_1=2\int_0^b\frac{\sqrt{y(b-y)}}{1+\delta y}\,\dd y=\frac{2\pi}{\delta}\Big[\frac b2+\varepsilon-\sqrt{\varepsilon(b+\varepsilon)}\Big],
\end{equation}
where we used $\int_0^b\sqrt{y(b-y)}\,\dd y/(y+\varepsilon)=\pi\big[\frac b2+\varepsilon-\sqrt{\varepsilon(b+\varepsilon)}\big]$. 
Therefore, exactly and for all $\beta$,
\begin{equation}
t(b)=\frac{(2+\beta)\,b}8+\frac\beta4\Big[\varepsilon-\sqrt{\varepsilon(b+\varepsilon)}\Big],\qquad
t'(b)=\frac18\Big[(2+\beta)-\beta\sqrt{\frac\varepsilon{b+\varepsilon}}\,\Big].
\end{equation}

\bigskip

\emph{(ii)} From \eqref{eq:tclosed} it follows
\begin{equation}
t'(b)=\frac18\Big[(2+\beta)-\beta\sqrt{\frac\varepsilon{b+\varepsilon}}\,\Big].
\end{equation}
For $\beta\ge-2$ one has $t'>0$ and $t(b)\to\infty$, so solutions exist at every sea mean $t$. For $\beta<-2$, $t'(0)=\frac14>0$ and $t'$ is strictly decreasing in $b$, so $t$ has a unique maximum, at $\sqrt{\varepsilon/(b^*+\varepsilon)}=(|\beta|-2)/|\beta|$, i.e.
\begin{equation}
b^*=\frac{4\varepsilon\,(|\beta|-1)}{(|\beta|-2)^2},\qquad
t_{\max}(\beta,\delta)=t(b^*)=\frac1{2\delta\,|\beta+2|},
\label{eq:tmax}
\end{equation}
and $t$ decreases afterwards. Equation \eqref{eq:tmax} is therefore exact, for every $\delta$ and every $\beta<-2$. At the fold the density touches zero somewhere in $(0,b)$ and for $b>b^*$ it becomes negative, so that only the part $b\le b^*$ of the family has a non-negative density. We call it the physical branch.

\bigskip

\emph{(iii)} The condition $\gamma=0$ in \eqref{eq:param} reads
\begin{equation}
L_0(b_0)=\frac{2\pi}{|\beta|\delta}.
\label{eq:b0}
\end{equation}
The integral $L_0$ is elementary, $L_0=\pi\big[\varepsilon-\sqrt{\varepsilon(\varepsilon+b)}+b\,\mathrm{arcsinh}\sqrt{\varepsilon/b}\big]$. With $z:=\sqrt{(b+\varepsilon)/\varepsilon}\ge1$ and $\mathrm{arccoth}\,z=\frac12\ln\frac{z+1}{z-1}$ it becomes $L_0=\pi\varepsilon\,F(z)$, with
\begin{equation}
F(z):=1-z+(z^2-1)\,\mathrm{arccoth}\,z=1-\frac2{3z}-\frac2{15z^3}-\dots
\end{equation}
Since $\mathrm{arccoth}\,z=\sum_{k\ge0}z^{-(2k+1)}/(2k+1)>1/z$, one has $F'(z)=2\,(z\,\mathrm{arccoth}\,z-1)>0$, $F(1^+)=0$ and $F(z)<1$ with $F(\infty)=1$. Hence $L_0$ increases with $b$ and tends to $\pi/\delta$, so \eqref{eq:b0} has a solution, which is unique, if and only if $|\beta|>2$. The solution lies on the physical branch $b\le b^*$: the fold is at $z^*=|\beta|/(|\beta|-2)$, and $F(z^*)-(1-1/z^*)=(z^{*2}-1)(\mathrm{arccoth}\,z^*-1/z^*)>0$ with $1-1/z^*=2/|\beta|$, so $F(z^*)>2/|\beta|$ and therefore $b_0<b^*$. In particular $t_0:=t(b_0)<t_{\max}$. In terms of $z_0:=z(b_0)$, \eqref{eq:tclosed} reads
\begin{equation}
t_0=\varepsilon\,\frac{z_0-1}8\Big[2|\beta|-(|\beta|-2)(z_0+1)\Big],\qquad F(z_0)=\frac2{|\beta|},
\label{eq:t0exact}
\end{equation}
so that $t_0/\varepsilon$ and the ratio $t_0/t_{\max}$ depend on $\beta$ only, not on $\delta$.

\bigskip

\emph{(iv)} For $\beta\ge-2$ one has $\gamma(t)>0$ at all $t$ and $\mathcal A_*$ is monotonically decreasing in $t$: the minimum over $t\le1$ is at $t=1$, with no detached eigenvalue. For $\beta<-2$ the stationarity condition has the solution $t_0$ of \eqref{eq:t0exact}. Near $\beta=-2$, put $\eta:=|\beta|-2\to0^+$. From the expansion of $F$, $z_0=\frac4{3\eta}\big(1+\frac\eta2+O(\eta^2)\big)$, and inserting in \eqref{eq:t0exact},
\begin{equation}
t_0=\varepsilon\Big[\frac4{9\eta}-\frac1{18}+O(\eta)\Big],\qquad
\frac{t_0}{t_{\max}}=\frac89-\frac\eta9+O(\eta^2).
\end{equation}
This is the origin of the factor $\frac89$: the two terms of \eqref{eq:tclosed}, $-\eta b/8$ and $\frac{|\beta|}4\sqrt{\varepsilon b}$, both of order $1/\eta$ at $b_0\simeq16\varepsilon/(9\eta^2)$, contribute $-\frac29\,\varepsilon/\eta$ and $+\frac23\,\varepsilon/\eta$, against $t_{\max}=\frac12\,\varepsilon/\eta$.

The stationary solution is the actual sea mean only if $t_0<1$, i.e.\ for $\beta<\beta_{c2}$; otherwise the minimum over $t\le1$ is at $t=1$ and no eigenvalue detaches. The detached fraction is
\begin{equation}
\mu:=\max\{0,\,1-t(b_0)\},
\label{eq:mudet}
\end{equation}
and the threshold $\beta_{c2}$ is defined by $t(b_0(\beta_{c2}))=1$. Solving $t_0=1$ with the expansion above gives
\begin{equation}
\beta_{c2}(\delta)=-2-\frac4{9\delta}\Big(1-\frac1{18\delta}+O(\delta^{-2})\Big),\qquad
\mu=1-\frac4{9x}+O(\delta^{-1})\quad\text{at fixed }x:=-\delta(\beta+2)>\tfrac49 .
\end{equation}
\end{proof}

\begin{proposition}\label{prop:bc2}
For $z>1$ let
\begin{equation}
Q(z):=(z+1)\,\mathrm{arccoth}\,z-1,\qquad F(z)=(z-1)\,Q(z).
\end{equation}
The detachment threshold is given exactly, in parametric form, by
\begin{equation}\label{eq:bc2}
\beta_{c2}=-\frac2{(z-1)\,Q(z)},\qquad\delta=\frac{z-1}4\Big[z+1-\frac1{Q(z)}\Big],\qquad z\in(1,\infty).
\end{equation}
For every $\delta>0$ there is exactly one such $\beta_{c2}<-2$, and an eigenvalue is detached if and only if $\beta<\beta_{c2}$. Moreover, at the threshold the sea has $b_{c2}=(z^2-1)/\delta$, and
\begin{equation}\label{eq:gammaderc2}
\gamma_t=-\frac{16\,\delta^2}{(z^2-1)^2}<0,\qquad\gamma_\beta=2\delta\Big[\mathrm{arccoth}\,z-\frac z{(z+1)^2}\Big]>0 .
\end{equation}
\end{proposition}

\begin{proof}
The threshold is defined by $\gamma=0$ and $t=1$. By Proposition~\ref{prop:fold}, the first condition reads $F(z)=2/|\beta|$, with $z=\sqrt{1+\delta b}$, and Eq.~\eqref{eq:t0exact} then gives $\delta\,t_0=\tau(z)$, where $\tau(z)$ is the right-hand side of the second equation in \eqref{eq:bc2}. Setting $t_0=1$ gives \eqref{eq:bc2}. A direct computation gives
\begin{equation}
\tau'(z)=\frac{z\,Q^2-\mathrm{arccoth}\,z}{2Q^2},\qquad
z\,Q^2-\mathrm{arccoth}\,z=z(z+1)^2\Big[\mathrm{arccoth}\,z-\frac1z\Big]\Big[\mathrm{arccoth}\,z-\frac z{(z+1)^2}\Big].
\end{equation}
Since $\mathrm{arccoth}\,z>1/z>z/(z+1)^2$, one has $\tau'>0$. Moreover $\tau\to0$ as $z\to1$ and $\tau\simeq z/3$ as $z\to\infty$, so that $\tau(z)=\delta$ has exactly one solution. The sea mean at $\gamma=0$ is $t_0=\tau(z_0)/\delta$ with $F(z_0)=2/|\beta|$. Since $F$ is increasing, $t_0$ decreases strictly with $|\beta|$, hence $t_0<1$ if and only if $\beta<\beta_{c2}$.

For the derivatives, \eqref{eq:H1closed} and \eqref{eq:tclosed} give
\begin{equation}
\partial_b\gamma=-\frac{16}{b^2}\,\partial_bt,\qquad\partial_\beta\gamma\big|_b=\frac{\gamma-4/b}\beta,\qquad\partial_\beta t\big|_b=\frac{(z-1)^2}{8\delta}.
\end{equation}
The first identity implies $\gamma_t=-16/b^2$. The other two, inserted in $\gamma_\beta=\partial_\beta\gamma|_b+(16/b^2)\,\partial_\beta t|_b$ at $\gamma=0$, give the second expression in \eqref{eq:gammaderc2}.
\end{proof}

Consequently the detached fraction is, for every $\beta<\beta_{c2}$, $\mu=1-\tau(z_0)/\delta$. At large $\delta$ one has $z\simeq3\delta$, and \eqref{eq:bc2} reproduces the expansion of Proposition~\ref{prop:fold}(iv). At small $\delta$ one has $z-1\simeq2\delta$ and $\beta_{c2}\simeq-1/\{\delta\,[\ln(1/\delta)-1]\}$.

%%%%%%%%%

\subsection{Results}\label{sec:hardres}

\begin{figure}[ht]
\centering
\includegraphics[width=0.6\textwidth]{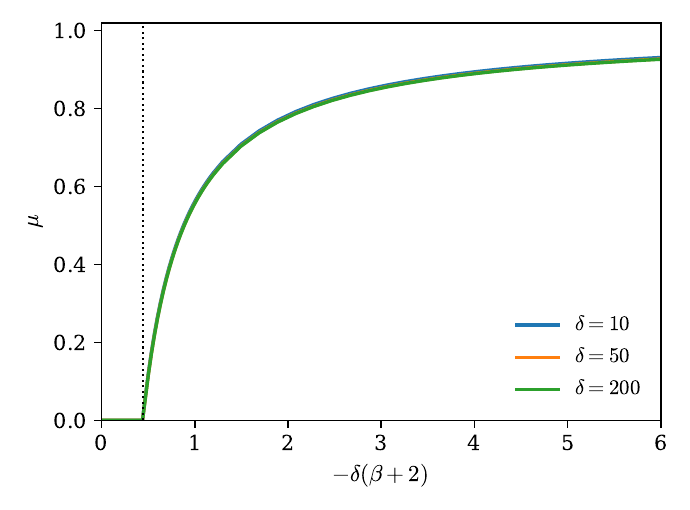}
\caption{Detachment of one eigenvalue: detached fraction $\mu$ as a function of $-\delta(\beta+2)$ for $\delta=10,50,200$; the dotted line marks $4/9$ and the dashed curve is the limit $1-4/(9x)$ for $\delta\to\infty$.}
\label{fig:detach}
\end{figure}

The detached fraction $\mu$, Eq.~\eqref{eq:mudet}, is shown in Fig.~\ref{fig:detach}. It is plotted against $-\delta(\beta+2)$, because at large $\delta$ all curves collapse on the single curve $\mu=\max\{0,\,1-4/(9x)\}$, $x:=-\delta(\beta+2)$ (Section~\ref{sec:fold}), which vanishes at the threshold $x=4/9$ and rises steeply above it.

The growth of $\mu$ is steep: it spans a window $|\beta+2|\sim1/\delta$. When $\delta\to\infty$ this window shrinks to zero and $t_0\sim t_{\max}\to0$, so $\mu$ jumps from $0$ to $1$ at $\beta=-2$: the typical state goes from the hard-edge phase directly to a separable state.

For large $\delta$ the sequence of regimes as $\beta$ decreases is:
\begin{enumerate}
\item $\beta>\beta_{c1}(\delta)$, with $\beta_{c1}\simeq\delta^{-1/2}$: gapped phase with soft edges at $a>0$ and $b$ (Marchenko--Pastur at $\delta\to\infty$);
\item $\beta_{c2}<\beta<\beta_{c1}$: hard-edge phase, with no gap and $\rho\sim x^{-1/2}$ at $\nu=1$;
\item $\beta<\beta_{c2}\simeq-2-4/(9\delta)$: one eigenvalue detached, carrying a fraction $\mu(\beta,\delta)$ of the energy.
\end{enumerate}
The value of $\beta_{c1}(\delta)$ and the nature of the two transitions are derived in Section~\ref{sec:fe}.

%%%%%%%%%%%%%%%%%%%%%%%%%%%%%%%%%%%%%%%%%%%%%%%%%%%%%%%%%%%%%%%

\section{Free energy and the order of the transitions}\label{sec:fe}

This section determines the free energy of the model through its first derivative $h=\partial f/\partial\beta$, which a virial identity reduces to a few spectral averages of the equilibrium density. With it we show that the detachment of one eigenvalue is a second-order transition, and that the closing of the gap is a much weaker, fourth-order singularity whose location $\beta_{c1}(\delta)$ we obtain analytically.

\subsection{The free energy through its first derivative}

Let $f(\beta,\delta):=\min_\rho\mathcal A_\beta[\rho]$ so that $Z\sim\ee^{-n^2f}$, where
\begin{equation}
\mathcal A_\beta[\rho]:=\beta h[\rho]-\iint_{[0,\infty)^2}\ln|x-y|\,\rho(x)\rho(y)\,\dd x\,\dd y,\qquad h[\rho]:=h_0-\delta\langle\phi\rangle_\rho,
\end{equation}
and $h_0=(\delta+1)\ln(1+1/\delta)$ as in Section~\ref{sec:neg}. This is the functional $\mathcal A$ of Eq.~\eqref{eq:calArho}, with potential $\mathsf U=-\beta\delta\phi$, plus the constant $\beta h_0$: $\mathcal A_\beta[\rho]=\mathcal A[\rho]+\beta h_0$. The constant does not change the equilibrium density, but it is needed for $\partial_\beta f=h$. Because $\mathcal A_\beta$ is linear in $\beta$ (the double integral is the continuum limit of the pair sum $\frac2{n^2}\sum_{j<k}\ln|x_j-x_k|$ of the Vandermonde, with one density for each member of the pair), the envelope theorem gives
\begin{equation}
\frac{\partial f}{\partial\beta}=h[\rho_*]\equiv h(\beta,\delta),\qquad
\frac{\partial^2f}{\partial\beta^2}=\chi:=\frac{\dd h}{\dd\beta},
\label{eq:fh}
\end{equation}
where $\rho_*$ is the equilibrium density, including its sea in the detached phase (the detached eigenvalue contributes $O(\ln n/n)$ to $h$). We therefore characterize the transitions through $h$ and its derivatives, which avoids computing $f$ itself.

\bigskip

Multiply \eqref{eq:sie2} by $x\rho(x)$ and integrate. Symmetrizing $x/(x-y)$ under $x\leftrightarrow y$ gives 
\begin{equation}
\int_0^\infty x\rho(x)\,\PV\!\!\int_0^\infty\frac{\rho(y)}{x-y}\,\dd y\,\dd x=
\tfrac12\iint_{[0,\infty)^2}\rho(x)\rho(y)\,\dd x\,\dd y=\tfrac12
\end{equation}
on the left, by the normalization $\int_0^\infty\rho(x)\,\dd x=1$, hence
\begin{equation}
\langle xW(x)\rangle_\rho=1\ \Longrightarrow\ \gamma\,t-\beta\delta\Big\langle x\ln\Big(1+\frac\varepsilon x\Big)\Big\rangle_\rho=1,
\label{eq:virial}
\end{equation}
where $t=\langle x\rangle_\rho$ is the sea mean of Section~\ref{sec:neg}: $t=1$ in the soft-edge and hard-edge phases, and $t=1-\mu$ in the detached phase. Since $\phi(x)=x\ln(1+\varepsilon/x)+\varepsilon\ln(x+\varepsilon)$ and $h=h_0-\delta\langle\phi\rangle_\rho$, we get
\begin{equation}
h(\beta,\delta)=(\delta+1)\ln\Big(1+\frac1\delta\Big)-\frac{\gamma t-1}{\beta}-\Lambda,\qquad
\Lambda:=\big\langle\ln(x+\varepsilon)\big\rangle_\rho .
\label{eq:hformula}
\end{equation}
In the detached phase $\gamma=0$ and $t=t_0$.

\bigskip

Let $g(u):=\langle1/(u+x)\rangle_\rho=-G(-u)$ for $u>0$. Since $\frac{\dd}{\dd u}\langle\ln(x+u)\rangle_\rho=g(u)$ and $\langle\ln(x+u)\rangle_\rho=\ln u+O(1/u)$,
\begin{equation}
\Lambda=\ln\varepsilon-\int_\varepsilon^\infty\Big(g(u)-\frac1u\Big)\dd u .
\end{equation}
For the soft-edge solution on $[a,b]$ and for the hard-edge solution on $[0,b]$, respectively,
\begin{align}
g(u)&=-\frac{\sqrt{(u+a)(u+b)}}{2\pi}\int_a^b\frac{W(y)}{(u+y)\,s(y)}\,\dd y,\\
g(u)&=\frac1{2\pi}\sqrt{\frac{u+b}u}\int_0^b\sqrt{\frac y{b-y}}\;\frac{W(y)}{u+y}\,\dd y .
\end{align}

%%%%%%%%%%%%%%

\subsection{Detachment transition: second order}\label{sec:second}

\begin{proposition}\label{prop:second}
Let $\gamma_\beta:=\partial_\beta\gamma(\beta_{c2},1)>0$ and $\gamma_t:=\partial_t\gamma(\beta_{c2},1)<0$. For $\beta\to\beta_{c2}^-$ the detached fraction and the free energy of the detached phase are
\begin{equation}
\mu=\frac{\gamma_\beta}{|\gamma_t|}\,(\beta_{c2}-\beta),\qquad
f_{\rm det}-f_{\rm hard}=-\frac{\gamma_\beta^2}{2|\gamma_t|}(\beta-\beta_{c2})^2 ,
\end{equation}
where $f_{\rm hard}$ is the analytic continuation of the hard-edge free energy. Hence $f$ and $h=f'$ are continuous at $\beta_{c2}$ while $\chi=h'$ jumps, by $-\gamma_\beta^2/|\gamma_t|$: the detachment is a second-order transition. At finite $\delta$ it is continuous, and there is no metastable coexistence.
\end{proposition}

\begin{proof}
Using the envelope relation \eqref{eq:envelope}, we determine which derivative of the free energy is discontinuous at the detachment threshold $\beta_{c2}$. In the hard-edge phase $\gamma(\beta,t)>0$ for all $t\le1$. At $\beta_{c2}$ the stationarity condition $\gamma(\beta_{c2},1)=0$ is met. Near $(\beta_{c2},1)$ write $\gamma\simeq\gamma_\beta(\beta-\beta_{c2})+\gamma_t(t-1)$ with $\gamma_\beta>0$ and $\gamma_t<0$. With $s:=1-t\ge0$, \eqref{eq:envelope} gives
\begin{equation}
\mathcal A_*(t)-\mathcal A_*(1)=\gamma_\beta(\beta-\beta_{c2})\,s+\frac{|\gamma_t|}2s^2 ,
\end{equation}
which for $\beta<\beta_{c2}$ is minimized at
\begin{equation}
\mu=s_0=\frac{\gamma_\beta}{|\gamma_t|}\,(\beta_{c2}-\beta),\qquad
f_{\rm det}-f_{\rm hard}=-\frac{\gamma_\beta^2}{2|\gamma_t|}(\beta-\beta_{c2})^2 .
\end{equation}
Here $f_{\rm det}(\beta,\delta):=\min_{t\le1}\mathcal A_*(t)$ is the free energy of the phase with a detached eigenvalue, and $f_{\rm hard}:=\mathcal A_*(1)$ is the analytic continuation of the hard-edge free energy (with no detached eigenvalue) beyond $\beta_{c2}$. Hence $f$ and $h$ are continuous at $\beta_{c2}$ while $\chi:=\dd h/\dd \beta$ jumps by 
\begin{equation}
\chi(\beta_{c2}^-)-\chi(\beta_{c2}^+)=-\frac{\gamma_\beta^2}{|\gamma_t|}.
\label{eq:jump}
\end{equation}
This is a second-order transition. At finite $\delta$ it is moreover continuous: $\mu$ grows from $0$ at $\beta_{c2}$ and, near the threshold, $\mathcal A_*$ has the form above with a single stationary point, so there is no metastable coexistence.
\end{proof}

By Proposition~\ref{prop:bc2} the hypotheses $\gamma_\beta>0$ and $\gamma_t<0$ hold for every $\delta>0$, and both the slope of $\mu$ and the jump of $\chi$ are known exactly:
\begin{equation}
\frac{\gamma_\beta}{|\gamma_t|}=\frac{(z^2-1)^2}{8\delta}\Big[\mathrm{arccoth}\,z-\frac z{(z+1)^2}\Big],\qquad
-\frac{\gamma_\beta^2}{|\gamma_t|}=-\frac{(z^2-1)^2}4\Big[\mathrm{arccoth}\,z-\frac z{(z+1)^2}\Big]^2,
\end{equation}
with $z(\delta)$ given by \eqref{eq:bc2}.

\begin{figure}[ht]
\centering
\includegraphics[width=0.85\textwidth]{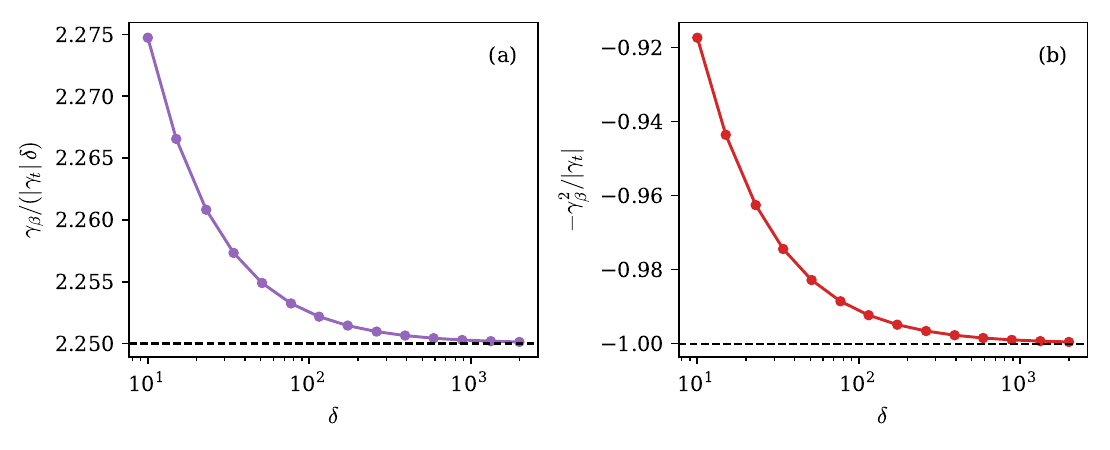}
\caption{Second-order character of the detachment. (a) Ratio $\gamma_\beta/(|\gamma_t|\delta)$ as a function of $\delta$; the dashed line is the limit $9/4$. (b) Jump of the susceptibility $\chi=\dd h/\dd\beta$ at $\beta_{c2}$, $-\gamma_\beta^2/|\gamma_t|$, as a function of $\delta$; the dashed line is the limit $-1$.}
\label{fig:jump}
\end{figure}

\begin{remark}
Two further results follow, which are shown in Fig.~\ref{fig:jump}. First (panel (a)), the ratio $\gamma_\beta/|\gamma_t|$ tends to $\frac94\delta$ at large $\delta$, so that $\mu\simeq\frac94\delta\,(\beta_{c2}-\beta)$ near the threshold. Second (panel (b)), the jump \eqref{eq:jump} of $\chi$ tends to $-1$ as $\delta\to\infty$, while the one-sided slopes themselves grow with $\delta$. The window $|\beta+2|\sim1/\delta$ in which $\mu$ goes from $0$ to $O(1)$ (Section~\ref{sec:hardres}) shrinks, so that in this limit the density of the sea passes directly from the hard-edge phase to a separable state.
\end{remark}

%%%%%%%%%

\subsection{Gap closing: fourth-order singularity}\label{sec:gap}

\begin{figure}[ht]
\centering
\includegraphics[width=0.85\textwidth]{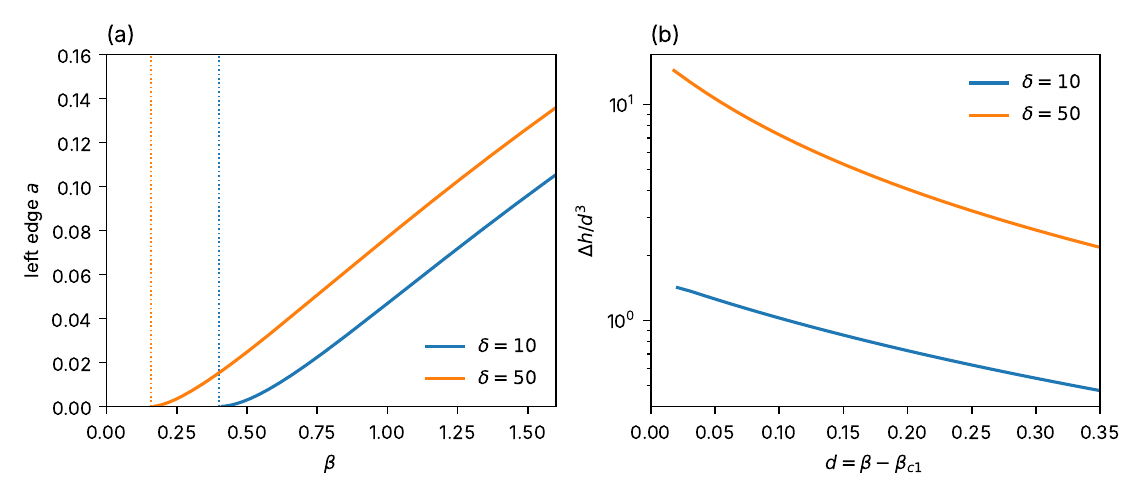}
\caption{Gap closing. (a) Left edge $a$ of the soft-edge solution as a function of $\beta$ for $\delta=10$ and $\delta=50$; dotted lines mark $\beta_{c1}$. (b) Ratio $\Delta h/d^3$, with $\Delta h$ the difference between the soft-edge $h$ and the continuation of the hard-edge $h$, and $d:=\beta-\beta_{c1}$, on a logarithmic scale; for both values of $\delta$ the ratio approaches a constant as $d\to0$, in agreement with Proposition~\ref{prop:gap}.}
\label{fig:gap}
\end{figure}

The soft-edge phase ends where the left edge $a$ reaches the wall at $0$. At $a=0$ the conditions (C2) and (C3) coincide with (H1) and (H2) at $t=1$, while (C1) becomes $J_0=0$. The soft-edge family therefore joins the hard-edge family of Section~\ref{sec:hard} at $a=0$, at the value $\beta_{c1}(\delta)>0$ where $J_0(\beta_{c1})=0$. Following the soft-edge solution numerically in $\beta$ at fixed $\delta$, the left edge $a$ decreases monotonically and vanishes at $\beta_{c1}$, as shown in Fig.~\ref{fig:gap}(a).

Below $\beta_{c1}$ there is no soft-edge solution, because it would need $a<0$, and the hard-edge solution takes over. In particular $\beta=0$ is not special at finite $\delta$: it lies inside the hard-edge phase. 

\bigskip

At $a=0$ the condition $J_0=0$ reads $\gamma=2\beta\delta\,\vartheta$. With $t=1$, the three conditions (C1)--(C3) at $a=0$, which are equivalent to $J_0=0$ together with \eqref{eq:H1closed} and \eqref{eq:H2closed}, read, as equations for $(b,\gamma,\beta)$,
\begin{equation}
\gamma=2\beta\delta\,\vartheta,\qquad
\frac{\gamma b}2-\beta\delta\,\ell_0=2,\qquad
\frac{3}{16}\gamma b^2-\frac{\beta\delta}2\,\ell_1=1+\frac b2 .
\end{equation}
These equations can be solved exactly.

\begin{proposition}\label{prop:bc1}
Let $\varepsilon=1/\delta$. The soft-edge family reaches the wall at $t=1$ at exactly one point,
\begin{equation}\label{eq:bc1}
\beta_{c1}(\delta)=\frac{3\varepsilon+\sqrt{9\varepsilon^2+16\varepsilon}}4=\frac{3+\sqrt{9+16\delta}}{4\delta},\qquad
b_{c1}=\frac{8+4\varepsilon}{2+\beta_{c1}},\qquad
\gamma_{c1}=2\beta_{c1}\delta\,\operatorname{arcsinh}\sqrt{\varepsilon/b_{c1}} .
\end{equation}
\end{proposition}

\begin{proof}
From \eqref{eq:H1closed}, using $\delta\,\ell_0=1-\sqrt{1+\delta b}+b\,\delta\,\vartheta$, one finds along the hard-edge family
\begin{equation}\label{eq:J0closed}
J_0=\pi\,(\gamma-2\beta\delta\,\vartheta)=\frac{2\pi}{b}\Big[2+\beta\big(1-\sqrt{1+\delta b}\big)\Big].
\end{equation}
Hence $J_0=0$ requires $\beta>0$ and $\sqrt{1+\delta b}=1+2/\beta$, i.e.\ $b=4\varepsilon(\beta+1)/\beta^2$. Then $\sqrt{\varepsilon(b+\varepsilon)}=\varepsilon(1+2/\beta)$, and the condition $t(b)=1$ in \eqref{eq:tclosed} becomes $(2+\beta)\,b/8-\varepsilon/2=1$, which gives $b_{c1}$ in \eqref{eq:bc1}. Equating the two expressions of $b$ yields
\begin{equation}
2\beta^2-3\varepsilon\beta-2\varepsilon=0,
\end{equation}
whose unique positive root is $\beta_{c1}$. Finally, $\gamma_{c1}$ follows from $J_0=0$.
\end{proof}

At large $\delta$, with $\nu:=\delta^{-1/2}$, Eq.~\eqref{eq:bc1} gives
\begin{equation}
\beta_{c1}=\nu+\tfrac34\nu^2+\tfrac9{32}\nu^3+O(\nu^5),\quad
b_{c1}=4-2\nu+\tfrac32\nu^2-\tfrac9{16}\nu^3+O(\nu^5),\quad
\gamma_{c1}=1+\nu+\tfrac13\nu^2-\tfrac3{32}\nu^3+O(\nu^4),
\end{equation}
so that $\beta_{c1}\simeq\delta^{-1/2}$, with the Marchenko--Pastur values $\gamma=1$, $b=4$ at leading order.

\bigskip

%%%%%%%%

The order of the transition follows from the analytic structure of the closed forms \eqref{eq:C1closed}--\eqref{eq:C3closed}. Two facts are used. First, the left edge enters these equations only through $q:=\sqrt a$: through $\sigma_0=q\sqrt b$ and through $\ln\big[(\sqrt{a+\varepsilon}+\sqrt{b+\varepsilon})/(q+\sqrt b)\big]$, while $\sqrt{a+\varepsilon}$ is analytic in $q$ because $\varepsilon>0$. Second, the hard-edge solution is the member $q=0$ of the same family. For $\beta$ and $q$ near $(\beta_{c1},0)$ let $(b,\gamma)(\beta,q)$ solve (C2) and (C3) (the solution exists and is analytic by the implicit function theorem, because the Jacobian
$\mathsf J:=\frac{\partial(F_2,F_3)}{\partial(b,\gamma)}\Big|_{(\beta_{c1},0)}$,
where $F_2$ and $F_3$ are the differences between the left- and right-hand sides of \eqref{eq:C2closed} and \eqref{eq:C3closed}, is nonsingular: at $q=0$ these are the equations \eqref{eq:H1closed}--\eqref{eq:H2closed} at $t=1$, and one finds $\det\mathsf J=-b_{c1}\,t'(b_{c1})<0$, with $b_{c1}:=b(\beta_{c1},0)$ and $t'(b)>0$ for $\beta>0$, see the proof of Proposition~\ref{prop:fold}) and let $M_0(\beta,q)$ be the quantity $M_0=\int_a^bW\,\dd y/s$ of Section~\ref{sec:onecut} at $a=q^2$ and at $(b,\gamma)(\beta,q)$, which by \eqref{eq:C1closed} equals
\begin{equation}
M_0(\beta,q)=\pi\Big[\gamma-2\beta\delta\,\ln\frac{\sqrt{q^2+\varepsilon}+\sqrt{b+\varepsilon}}{q+\sqrt b}\Big].
\end{equation}
Then $M_0(\beta,0)=J_0(\beta)$, and the soft-edge solution is the zero $q=q_s(\beta)$ of $M_0(\beta,\cdot)$, with $a=q_s^2$. Write $m_\beta:=\partial_\beta M_0(\beta_{c1},0)=J_0'(\beta_{c1})$ and $m_q:=\partial_qM_0(\beta_{c1},0)$.

\begin{proposition}\label{prop:gap}
Let $\beta_{c1}$ and $b_{c1}$ be given by \eqref{eq:bc1}, and let $d:=\beta-\beta_{c1}$. Then:
\begin{enumerate}
\item[(i)] $m_\beta=-\pi\,(3\beta_{c1}+4)/\big[b_{c1}\beta_{c1}(\beta_{c1}+1)\big]<0$, $m_q=2\pi\beta_{c1}\delta/\sqrt{b_{c1}}$, and $a(\beta)=\kappa\,d^2\,(1+O(d))$ for $d>0$, with $\kappa=(m_\beta/m_q)^2$.
\item[(ii)] The analytic continuations $f_{\rm soft}$ and $f_{\rm hard}$ of the soft-edge and hard-edge free energies through $\beta_{c1}$ differ by
\begin{equation}
f_{\rm soft}-f_{\rm hard}=C\,d^4\,(1+O(d)),\qquad C=\frac{b_{c1}}{24\pi^2}\,\frac{m_\beta^4}{m_q^2}>0,
\end{equation}
and therefore $h_{\rm soft}-h_{\rm hard}=4C\,d^3\,(1+O(d))$.
\item[(iii)] For $\delta\to\infty$, $\kappa=1+O(\delta^{-1/2})$ and $C=\frac{\delta}6\,\big(1+O(\delta^{-1/2})\big)$.
\end{enumerate}
\end{proposition}

Figure~\ref{fig:gap}(b) tests the order of this transition: $\Delta h/d^3$, with $\Delta h=h_{\rm soft}-h_{\rm hard}$, tends to the finite nonzero constant $4C$ as $d\to0$, so $\Delta h$ vanishes as $d^3$ and the two free energies differ as $d^4$. One finds $C\simeq0.40$ at $\delta=10$ and $C\simeq4.4$ at $\delta=50$; $C$ grows with $\delta$ and approaches $\delta/6$ only slowly.

\begin{proof}
\emph{(i)} Since $M_0(\beta,0)=J_0(\beta)$, we differentiate \eqref{eq:J0closed} along $t(b)=1$. At $\beta=\beta_{c1}$ the bracket vanishes and $s:=\sqrt{1+\delta b}=1+2/\beta$, so that
\begin{equation}
m_\beta=\frac{2\pi}{b}\Big[1-s-\frac{\beta\delta}{2s}\,\frac{\dd b}{\dd\beta}\Big],\qquad
\frac{\dd b}{\dd\beta}=-\frac{\partial_\beta t}{t'(b)}=-\frac{\varepsilon\,(\beta+2)}{\beta^2(\beta+1)},
\end{equation}
where $\partial_\beta t=\varepsilon/(2\beta^2)$ and $t'(b)=(\beta+1)/[2(\beta+2)]$. Inserting these expressions gives the value of $m_\beta$ stated above. Moreover, at $q=0$ one has $\partial_qm=\partial_q r^2=\partial_q\sigma_\varepsilon=0$, $\partial_q\sigma_0=\sqrt b$ and $m=r=b/2$. The explicit $q$-derivatives of the left-hand sides of \eqref{eq:C2closed} and \eqref{eq:C3closed} then vanish: in (C2) the logarithm contributes $-\sqrt b$ and $\sigma_0$ contributes $+\sqrt b$; in (C3) the three contributions are $-\tfrac34b^{3/2}$, $+b^{3/2}$ and $-\tfrac14b^{3/2}$. Hence $\partial_qb=\partial_q\gamma=0$ at $q=0$, and only the explicit dependence of $M_0$ on $q$ survives, through $-\ln(q+\sqrt b)$: $m_q=2\pi\beta_{c1}\delta/\sqrt{b_{c1}}$. The zero $q_s$ of $M_0$ is then $q_s=-(m_\beta/m_q)\,d+O(d^2)$ by the implicit function theorem, which gives (i). It also explains why $a\propto d^2$: $M_0$ is linear in $q=\sqrt a$.

\bigskip

\emph{(ii)} For $a\ge0$ let $\Phi(\beta,a)$ be the minimum of $\mathcal A_\beta$ over densities supported on $[a,\infty)$ with $\int\rho=1$ and $\int x\rho=1$. In the variable $x'=x-a$ the problem depends on $a$ only through $\mathsf U(x'+a)$ and the mean constraint $\int x'\rho\,\dd x'=1-a$, so the envelope theorem gives $\partial_a\Phi=\gamma+\int \mathsf U'\rho\,\dd x=\int_a^bW\rho\,\dd x$. With $G(x\pm i0)=\frac12W\mp i\pi\rho$ one has $G(x-i0)^2-G(x+i0)^2=2\pi i\,W\rho$. The function $G^2$ is analytic outside the cut and $O(z^{-2})$ at infinity, and near the wall $\rho\simeq K/\sqrt{x-a}$, so $G^2\simeq\pi^2K^2/(a-z)$, with $K$ the constant of Section~\ref{sec:hardedge}. Closing the contour around the cut and excising a small circle around $z=a$ gives 
$\int_a^bW\rho\,\dd x=\pi^2K^2$, the pressure of the Coulomb gas on the wall (cf.\ the hard-wall Coulomb gas of Refs.~\cite{dean06,dean08}). Since $K=\sqrt{b-a}\,M_0/(2\pi^2)$,
\begin{equation}
\partial_a\Phi=\frac{(b-a)\,M_0^2}{4\pi^2},\qquad
\partial_q\Phi=2q\,\partial_a\Phi=\frac{q\,(b-q^2)\,M_0^2}{2\pi^2}.
\end{equation}
(For the linear potential $\mathsf U=\kappa x$ this reduces to $\mathrm dE/\mathrm da=\kappa$, as it must, since the problem is translation invariant.) The function $\Phi(\beta,q^2)$ is analytic in $(\beta,q)$: $\partial_\beta\Phi=h$ is given by \eqref{eq:hformula}, in which $b$, $\gamma$ and $\Lambda$ are analytic in $(\beta,q)$ by the same argument as for $M_0$. The identity above, which holds where the density is positive, therefore holds for the analytic continuation to $M_0<0$.

The hard-edge energy is $f_{\rm hard}=\Phi(\beta,0)$. At $q=q_s$ the amplitude of the inverse-square-root vanishes and the hard-wall solution coincides with the soft-edge solution, so $f_{\rm soft}=\Phi(\beta,q_s)$, for both signs of $d$. With $M_0=m_q(q-q_s)\,(1+O(q)+O(d))$ and $b=b_{c1}+O(d)$,
\begin{equation}
f_{\rm soft}-f_{\rm hard}=\int_0^{q_s}\frac{q\,(b-q^2)\,M_0^2}{2\pi^2}\,\dd q
=\frac{b_{c1}m_q^2}{2\pi^2}\int_0^{q_s}q\,(q-q_s)^2\,\dd q\,\big(1+O(d)\big)=\frac{b_{c1}m_q^2}{24\pi^2}\,q_s^4\,\big(1+O(d)\big),
\end{equation}
and $q_s^4=(m_\beta/m_q)^4d^4(1+O(d))$ gives $C$. Since $\partial_\beta f=h$ on both branches, $h_{\rm soft}-h_{\rm hard}=\partial_\beta(f_{\rm soft}-f_{\rm hard})=4Cd^3(1+O(d))$, which is (ii).

\bigskip

\emph{(iii)} From (i) and (ii) one has exactly
\begin{equation}
\kappa=\Big[\frac{3\beta_{c1}+4}{2\delta\,\beta_{c1}^2(\beta_{c1}+1)\sqrt{b_{c1}}}\Big]^2,\qquad
C=\frac{b_{c1}}{24\pi^2}\,\frac{m_\beta^4}{m_q^2}.
\end{equation}
Since $\beta_{c1}=\nu+O(\nu^2)$ and $b_{c1}=4+O(\nu)$ with $\nu=\delta^{-1/2}$, we have $m_\beta=-\pi\delta^{1/2}(1+O(\nu))$ and $m_q=\pi\delta^{1/2}(1+O(\nu))$, so that $\kappa=1+O(\nu)$ and $C=\delta/6\,(1+O(\nu))$, which is (iii).
\end{proof}

\begin{corollary}
The functions $f$, $h=f'$, $\chi=h'$ and $h''$ are continuous at $\beta_{c1}$ and only $h'''$ jumps, i.e.\ the free energy is singular at fourth order, with a jump of $f''''$ equal to $24C$.
\end{corollary}

%%%%%%%%%%

The following table summarizes the phases of the signal--idler ensemble at large $n$, in order of decreasing $\beta$, together with the behavior of the free energy at the boundaries between them.

\begin{center}
\begin{tabular}{lll}
\toprule
Regime & Phase & Singularity of $f$\\
\midrule
$\beta>\beta_{c1}=(3+\sqrt{9+16\delta})/(4\delta)$ & gapped, soft edges & $\Delta h\propto(\beta-\beta_{c1})^3$ (fourth order)\\
$\beta_{c2}<\beta<\beta_{c1}$ & hard edge, $\rho\sim x^{-1/2}$ & analytic, including $\beta=0$\\
$\beta<\beta_{c2}\simeq-2-\frac4{9\delta}$ & one eigenvalue detached & $\chi$ jumps (second order)\\
\bottomrule
\end{tabular}
\end{center}

\begin{figure}[ht]
\centering
\includegraphics[width=\textwidth]{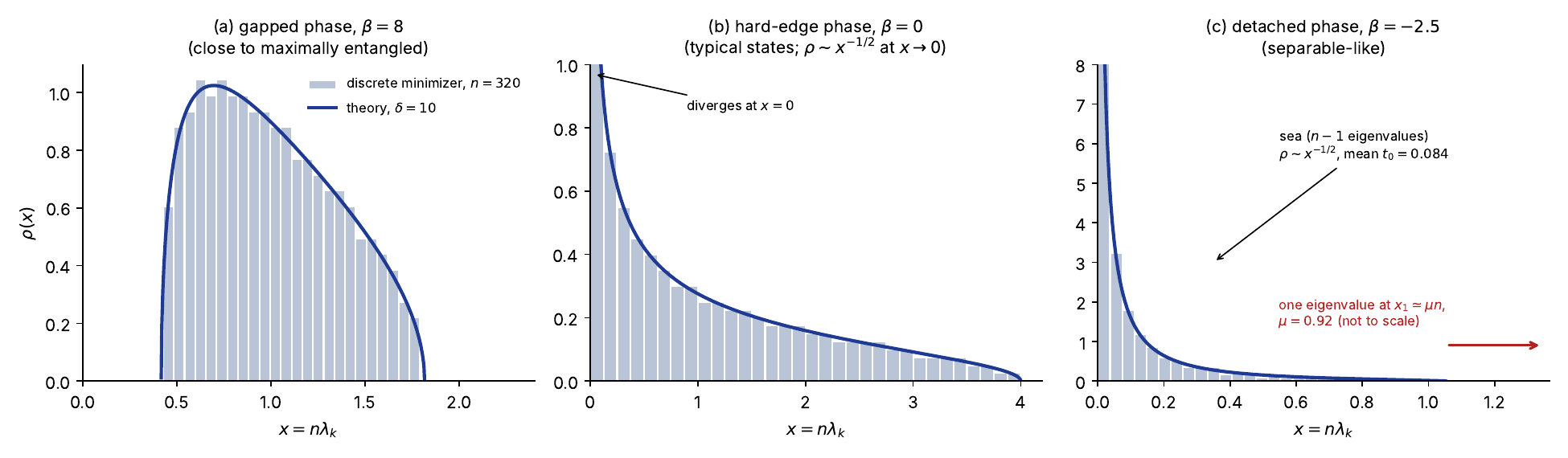}
\caption{Equilibrium density $\rho(x)$ of the rescaled eigenvalues $x=n\lambda_k$ at $\delta=10$ (blue), with the eigenvalue histogram of the discrete minimizer at $n=320$ (gray). (a) Gapped phase, $\beta=8$. (b) Hard-edge phase at $\beta=0$ (typical states), $\rho=\frac1{2\pi}\sqrt{(4-x)/x}$, diverging as $x^{-1/2}$ at the origin. (c) Detached phase, $\beta=-2.5$: the sea has hard-edge density with mean $t_0=0.084$ and one eigenvalue sits at $x_1\simeq\mu n$ with $\mu=0.92$ (arrow, not to scale).}
\label{fig:rho}
\end{figure}

Figure~\ref{fig:rho} shows the density in the three regimes, to be compared with Fig.~1 of Ref.~\cite{dahlsten}.

%%%%%%%%%%%%%%%%%%%%%%%%%%%%%%%%%%%%%%%%%%%%%%%%%%%%%%%%%%%%%%

\section{The full Gaussian manifold}\label{sec:full}

We now sample all pure Gaussian states, with the invariant measure of Ref.~\cite{lupo} (Theorem~1), $n_A=n_B=n$ and the same bias $\ee^{n\beta S}$. The difference with the signal--idler ensemble is that the reduced states may carry local squeezing, which costs energy but does not contribute to the entanglement. Here we first derive the exact measure of the symplectic eigenvalues and then state the main results on the phase structure; the derivations and proofs of the latter are in Appendix~\ref{app:full} since they parallel those of Sections~\ref{sec:onecut}, \ref{sec:mp}, \ref{sec:hard} and~\ref{sec:fe}.

\subsection{Exact measure for any number of modes}\label{sec:exact}

By Theorem~1 of Ref.~\cite{lupo} the invariant measure is $\prod_{h<k}(\nu_h^2-\nu_k^2)^2\prod_j\nu_j^2\,\dd^n\nu$ times the Haar measures of the local Gaussian unitaries of $A$ and $B$. A local unitary of $A$ has the Euler form: a passive transformation, described by a unitary matrix $U_1\in U(n)$, followed by single-mode squeezers with parameters $s_h$ and by a second passive transformation $U_2\in U(n)$. With $\lambda_h:=\cosh2s_h\ge1$ and the Vandermonde determinant $\Delta(\lambda):=\prod_{h<k}(\lambda_h-\lambda_k)$, its measure is $|\Delta(\lambda)|\,\dd^n\lambda\,\dd\mu(U_1)\,\dd\mu(U_2)$ (Theorem~2 there). The mean energy of $A$ depends on these local variables,
\begin{equation}
E_A=\sum_{h,k}|U_{1,hk}|^2\lambda_h\nu_k\ \ge\ \sum_k\nu_k ,
\end{equation}
where $U_2$ does not appear, because a passive transformation applied after the squeezers does not change the energy; its integral only contributes a constant. The same holds for $B$. The energy constraints are therefore not a function of $\sum_k\nu_k$ alone, in contrast to the signal--idler ensemble, where $\lambda_h=1$. Integrating out the local variables gives the density
\begin{align}
P(\vec\nu|E_A,E_B)&\propto g(\vec\nu,E_A)\,g(\vec\nu,E_B)\prod_{h<k}(\nu_h^2-\nu_k^2)^2\prod_j\nu_j^2,\label{eq:Pfull}\\
g(\vec\nu,E)&:=\int_{[1,\infty)^n}\!\dd^n\lambda\int_{U(n)}\!\dd\mu(U_1)\,\delta\Big(E-\sum_{hk}|U_{1,hk}|^2\lambda_h\nu_k\Big)|\Delta(\lambda)|,
\end{align}
which is Eqs.~(33)--(34) of Ref.~\cite{lupo}. In terms of the local symplectic transformation $S$ of $A$ one has $E_A=\frac12\mathrm{Tr}(D M)$ with $D:=\mathrm{diag}(\vec\nu,\vec\nu)$ and $M:=S^{T}S$ in the symmetric space $Sp(2n,\mathbb R)/U(n)$, so that $g(\vec\nu,E)=\int_{Sp(2n,\mathbb R)/U(n)}\dd\mu_{\rm inv}(M)\,\delta(E-\frac12\mathrm{Tr}\,DM)$ with $\dd\mu_{\rm inv}=\dd X\,\dd Y/(\det Y)^{n+1}$ in the Siegel coordinates $Z:=X+iY$ \cite{siegel}. The energy of $B$ has the same form, with its own local transformation, and both are fixed to the same value, $E_A=E_B=E$.

The integral $g$ can be computed exactly for every $n$. This is the key to all the results of this section.

\begin{theorem}\label{thm:g}
For every $n\ge1$, $E\ge\sum_k\nu_k$ and $\nu_k\ge1$,
\begin{equation}
g(\vec\nu,E)=c_n\,\frac{(E-\sum_k\nu_k)^{\,n(n+1)/2-1}}{\prod_l\nu_l\prod_{h<k}(\nu_h+\nu_k)},
\label{eq:g}
\end{equation}
with $c_n$ independent of $\vec\nu$ and $E$, and $g=0$ for $E<\sum_k\nu_k$.
\end{theorem}

\begin{proof}
Set $H_{\vec\nu}(M):=\frac12\mathrm{Tr}(DM)$. The Laplace transform of $g$ in $E$ is
\begin{equation}
\int_0^\infty\ee^{-sE}g(\vec\nu,E)\,\dd E=\int_{Sp(2n,\mathbb R)/U(n)}\ee^{-sH_{\vec\nu}(M)}\,\dd\mu_{\rm inv}(M),\qquad s>0 .
\end{equation}
The space $Sp(2n,\mathbb R)/U(n)$ is an elliptic coadjoint orbit of $Sp(2n,\mathbb R)$, hence a symplectic manifold whose Liouville measure is invariant, and therefore proportional to $\dd\mu_{\rm inv}$. The function $H_{\vec\nu}$ is the Hamiltonian of the action generated by the phase-space rotations with frequencies $\nu_k$, i.e.\ it is a component of the moment map of the torus $T^n$ of local mode rotations. It is proper and bounded from below, because $M>0$, $H_{\vec\nu}\ge\frac12\min_k\nu_k\,\mathrm{Tr}\,M$ and $H_{\vec\nu}\ge\sum_k\nu_k$. In the Siegel disk, i.e.\ on the complex symmetric matrices $Z$ with $\mathbbm 1-Z^\dagger Z>0$, the torus acts linearly as $z_{hk}\mapsto\ee^{i(\theta_h+\theta_k)}z_{hk}$. Hence its only fixed point is $Z=0$, i.e.\ $M=\mathbbm 1$, where $H_{\vec\nu}=\sum_k\nu_k$, and the weights of the flow of $H_{\vec\nu}$ there are $\nu_h+\nu_k$, $1\le h\le k\le n$, all positive. Under these conditions the Duistermaat--Heckman formula \cite{dh} holds also on non-compact manifolds (Theorem~2.2 of Ref.~\cite{pratowu}), and gives
\begin{equation}
\int\ee^{-sH_{\vec\nu}}\,\dd\mu_{\rm inv}=c_n'\,\frac{\ee^{-s\sum_k\nu_k}}{\prod_{h\le k}s\,(\nu_h+\nu_k)} .
\end{equation}
Since $\prod_{h\le k}(\nu_h+\nu_k)=2^n\prod_l\nu_l\prod_{h<k}(\nu_h+\nu_k)$, and the number of factors is $n(n+1)/2$, inverting the Laplace transform gives \eqref{eq:g}.
\end{proof}

The result agrees with Ref.~\cite{lupo} for $n=1$ ($g\propto1/\nu$, Eq.~(37) there) and for $n=2$ (Eq.~(44) there). Inserting \eqref{eq:g} in \eqref{eq:Pfull}, all the factors $\prod(\nu_h+\nu_k)$ and $\prod\nu_l$ cancel and
\begin{equation}
P(\vec\nu|E_A,E_B)\propto\prod_{h<k}(\nu_h-\nu_k)^2\;\Big(E_A-\sum_k\nu_k\Big)^{(n^2+n-2)/2}\Big(E_B-\sum_k\nu_k\Big)^{(n^2+n-2)/2}.
\label{eq:Pfull2}
\end{equation}
The Vandermonde is now in $\nu$ again, but the delta function of the signal--idler measure \eqref{eq:dmunu} is replaced by a power of the slack $E-\sum_k\nu_k$. With the bias $\ee^{+n\beta S}$ and $E_A=E_B=E$, the weight is $\Delta(\vec\nu)^2(E-\sum_k\nu_k)^{n^2+n-2}\ee^{n\beta S(\vec\nu)}$.

%%%%%%%%%%%%

\subsection{Phase structure at large \texorpdfstring{$n$}{n}}\label{sec:fullphase}

At large $n$, with $x$ and $\delta$ defined as before and $t:=\int x\rho(x)\,\dd x$ the fraction of the energy budget stored in entanglement, one has to minimize $\mathcal A[\rho]-\ln(1-t)$. The saddle-point equation is still \eqref{eq:sie2}, and the constraint $t=1$ is replaced by
\begin{equation}
\gamma(\beta,\delta,t)\,(1-t)=1 .
\end{equation}
The functional is strictly convex, so the equilibrium is unique and there are no first-order transitions.

\bigskip
 
Let $\beta_{c1}(\delta)>0$, which in this section refers to the full manifold, be defined by
\begin{equation}\label{eq:fullbc}
\delta=\frac{3\beta_{c1}+2}{2\beta_{c1}^2}+\frac1{\beta_{c1}\ln(1+\beta_{c1})}.
\end{equation}
For $\beta>\beta_{c1}$ the density has two soft edges, and for $\beta<\beta_{c1}$ it has a hard edge at the vacuum. The gap closes at $\beta_{c1}$ with a fourth-order singularity of the free energy, and this is the only singular point on the whole real line (Propositions~\ref{prop:fullhard}--\ref{prop:fullsoft} in Appendix~\ref{app:full} ). In particular, no eigenvalue detaches: at order $n^2$ a large eigenvalue would only reduce the energy left to local squeezing.

\bigskip

As $\beta\to-\infty$ the state becomes separable collectively, all the symplectic eigenvalues approaching the vacuum. For $\beta<-2$ and every $\delta$,
\begin{equation}
\langle\nu-1\rangle_\rho<\frac1{|\beta+2|}.
\end{equation}

\bigskip 
 
At $\beta=0$ the density is the Marchenko--Pastur law of mean $t^*=\frac12$ for every $\delta$: half of the energy budget is stored in entanglement. The entropy deficit tends to $1+\ln2$ per mode at large $\delta$.

\bigskip

\begin{figure}[ht]
\centering
\includegraphics[width=\textwidth]{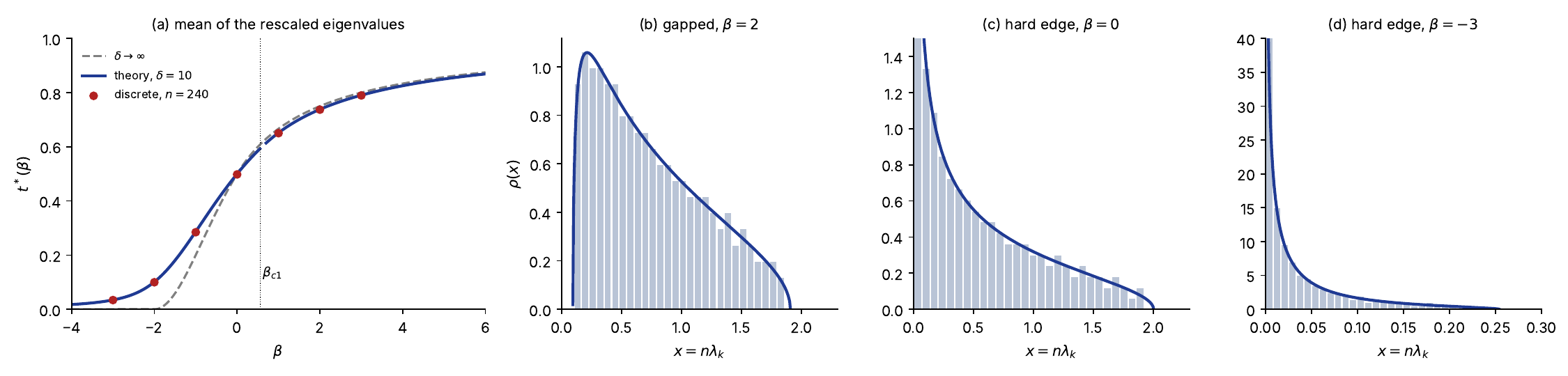}
\caption{Full Gaussian manifold at $\delta=10$. (a) Self-consistent mean $t^*(\beta)$: theory (blue), discrete minimizer at $n=240$ (dots) and $\delta\to\infty$ (dashed); the small gap in the blue curve is where the soft-edge solver loses accuracy near $\beta_{c1}$. (b)--(d) Density of $x=n\lambda_k$ at $\beta=2$ (gapped), $\beta=0$ and $\beta=-3$ (hard edge), with histograms of the discrete minimizer.}
\label{fig:full}
\end{figure}

For $\delta\to\infty$ one has $\beta_{c1}\simeq\sqrt2\,\delta^{-1/2}$, and
\begin{equation}
t^*=\frac{1+\beta}{2+\beta}\quad(\beta\gg\delta^{-1/2}),\qquad t^*=\frac{(2+\beta)^2}{4+(2+\beta)^2}\quad(-2<\beta\lesssim\delta^{-1/2}),
\end{equation}
while $t^*\to0$ for $\beta\le-2$. At finite $\delta$ the point $\beta=-2$ is only a crossover. Figure~\ref{fig:full} shows $t^*(\beta)$ and the densities.

%%%%%%%%%%%%%%%%%%%%%%%%%%%%%%%%%%%%%%%%%%%%%%%%%%%%%%%%%%%%%%

\section{Comparison with the finite-dimensional (qubit) case}\label{sec:cmp}

We compare three ensembles biased by an entanglement entropy: the qubit model of Ref.~\cite{facchi2013}, where the bias is the von Neumann entropy (for reviews of the finite-dimensional case see Ref.~\cite{dahlsten}), and the signal--idler and full Gaussian ensembles of this work. In all of them the eigenvalues form a Coulomb gas with a squared Vandermonde, i.e.\ Dyson index $2$ \cite{dyson,mehta,forrester}.

\subsection{Variables and constraints}

For qubits the two subsystems have dimension $N$, $x:=Np$ is the rescaled squared Schmidt coefficient, and the weight is $\ee^{-\beta N^2u}$ with $u:=\ln N-S$. The sign convention of $\beta$ is therefore the same as ours, and $u$ plays the role of $h$.

\begin{center}
\small
\begin{tabular}{p{2.7cm}p{3.7cm}p{3.7cm}p{4.1cm}}
\toprule
 & Qubits \cite{facchi2013} & Signal--idler & Full Gaussian manifold\\
\midrule
Variables & $p_i\in[0,1]$ & $\nu_k\ge1$ & $\nu_k\ge1$ and local squeezing\\
Constraint & $\sum_ip_i=1$ & $\sum_k\nu_k=E$ & $\sum_k\nu_k\le E$\\
Mean of $x$ & $1$ & $1$ & $t^*\in(0,1)$, fixed by $\gamma(1-t)=1$\\
Potential & $\beta x\ln x$ & $-\beta\delta\phi$, $\simeq-\beta\ln x$ at large $\delta$ & as signal--idler\\
\bottomrule
\end{tabular}
\end{center}

At $\beta=0$ all three have a Marchenko--Pastur density with a hard edge, of mean $1$ in the first two models and $\frac12$ in the third. For the signal--idler ensemble this is not accidental: in the variables $\lambda_j=(\nu_j-1)/(E-n)$ the measure of Ref.~\cite{lupo} reads $\prod_{h<k}(\lambda_h-\lambda_k)^2\prod_j\lambda_j^{n_B-n_A}\,\delta(1-\sum_j\lambda_j)$, which is the qubit measure with $N_A,N_B$ replaced by $n_A,n_B$. Moreover, at large $\delta$ and $\beta>0$ the signal--idler density is that of qubits without bias and with an effectively larger environment, $N_B/N_A=1+\beta$ (Eqs.~(44)--(45) of Ref.~\cite{dahlsten}), and the full-manifold density has the same shape, rescaled by $t^*=(1+\beta)/(2+\beta)$.

\subsection{Typical entanglement}

For qubits, Page's formula gives a mean entropy $\ln N-\frac12$ (Eqs.~(27)--(28) of Ref.~\cite{dahlsten}): the deficit with respect to the maximum is $1/2$ nat in total, negligible compared with $\ln N$. For Gaussian states the deficit is extensive, a finite fraction of $S_{\max}=O(n)$, in agreement with the observation in Section~7 of Ref.~\cite{dahlsten} that the micro-canonical averages are far from the maximum. There $\delta$ is the temperature $T$ of the canonical Gaussian state $\sigma_c=(1+2T)\mathbb 1$.

\begin{figure}[ht]
\centering
\includegraphics[width=0.6\textwidth]{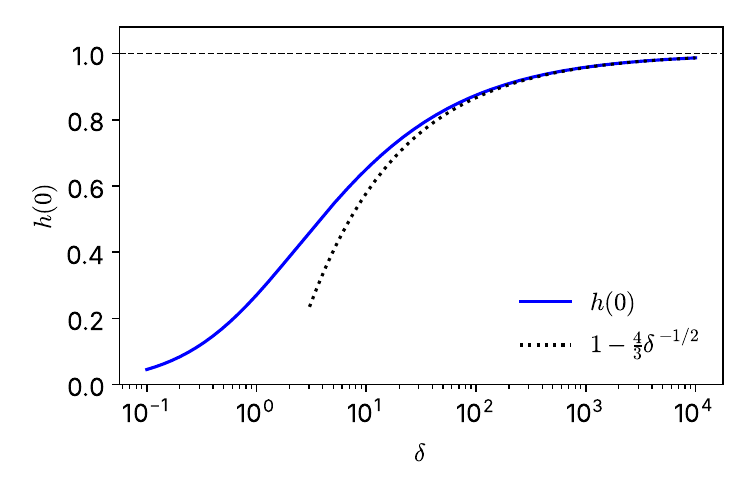}
\caption{Entropy deficit per mode $h(0)$ of the typical state as a function of $\delta$ (solid). The dashed line is the limit $h(0)=1$ and the dotted curve is $1-\frac43\,\delta^{-1/2}$.}
\label{fig:h0}
\end{figure}

In the signal--idler ensemble the deficit is $nh(0)$. At large $\delta$, $S\simeq n(\ln\delta+1)+n\langle\ln x\rangle_\rho$ with $\langle\ln x\rangle_\rho=-1$, so that the deficit is one nat per mode. For finite $\delta$ we computed $h(0)=h_0-\delta\langle\phi\rangle_\rho$ with the density $\rho=\frac1{2\pi}\sqrt{(4-x)/x}$, which is exact for every $\delta$. As shown in Fig.~\ref{fig:h0}, $h(0)$ increases with $\delta$ and tends to $1$, with $h(0)\simeq1-\frac43\,\delta^{-1/2}$ (numerically). On the full manifold the deficit tends to $1+\ln2$ per mode, since only half of the energy budget goes into entanglement. The mechanism in both Gaussian ensembles is that $\ln x$, unlike $x\ln x$, is sensitive to the small eigenvalues.

\subsection{Phase structure}

\begin{center}
\small
\begin{tabular}{p{2.7cm}p{3.7cm}p{3.9cm}p{3.9cm}}
\toprule
 & Qubits \cite{facchi2013} & Signal--idler & Full Gaussian manifold\\
\midrule
Gap closing (fourth order) & $\beta=\frac32$ & $\beta_{c1}=\frac{3+\sqrt{9+16\delta}}{4\delta}\simeq\delta^{-1/2}$ & $\beta_{c1}$ of Eq.~\eqref{eq:fullbc}, $\simeq\sqrt2\,\delta^{-1/2}$\\
Detachment & continuous, at $\beta=0$ & second order, at $\beta_{c2}$ of Eq.~\eqref{eq:bc2}, $\simeq-2-\frac4{9\delta}$ & none\\
Sea after detachment & Marchenko--Pastur, independent of $\beta$ at leading order & hard edge, depends on $\beta$ and $\delta$ & ---\\
Route to separability & one eigenvalue takes a finite weight & one eigenvalue takes a finite share of the energy & all eigenvalues approach the vacuum\\
\bottomrule
\end{tabular}
\end{center}

The gap closes with the same order in the three models because in all of them the derivative of the potential diverges logarithmically at the wall. This differs from the third-order transition usually found when a soft edge is pushed against a hard wall, as in the large deviations of the top eigenvalue of Gaussian and Wishart matrices \cite{dean06,dean08,majumdarvergassola,majumdarschehr} or in the Gross--Witten model \cite{gw}. The detachment occurs on different scales. For qubits the entropy carried by a detached eigenvalue $\mu$ is of order $\mu\ln N$, so it detaches as soon as $\beta<0$, with a size controlled by $\beta\ln N$; in the signal--idler ensemble the bias acts on every eigenvalue at order one and the threshold is finite. On the full manifold the energy constraint is not rigid, and there is nothing to gain by detaching an eigenvalue. The phase structure thus depends on which states are sampled, and not only on the form of the entropy. For comparison, with a bias through the purity \cite{depasquale} or through Rényi entropies of index larger than one \cite{nadal,nadal11} the detachment is of first order.

%%%%%%%%%%%%%%%%%%%%%%%%%%%%%%%%%%%%%%%%%%%%%%%%%%%%%%%%%%%%%%

\section{Conclusion}\label{sec:conclusion}

We have solved at large $n$ the statistical model for the bipartite entanglement of pure Gaussian states of $2n$ modes on the signal--idler submanifold, in which the symplectic eigenvalues of the reduced state are weighted by $\ee^{n\beta S}$.  The equilibrium density is characterized by three soft-edge conditions, given in closed form for every energy parameter $\delta$, and, for $\beta<0$, by a hard-edge solution in closed parametric form. The phase structure as a function of $\beta$ is as follows. For $\beta>\beta_{c1}(\delta)=(3+\sqrt{9+16\delta})/(4\delta)$ the density is gapped, with a Marchenko--Pastur law at large $\delta$. For $\beta_{c2}<\beta<\beta_{c1}$ it has a hard edge at the vacuum, and it contains the typical states at $\beta=0$. For $\beta<\beta_{c2}\simeq-2-4/(9\delta)$ one eigenvalue detaches from the bulk and carries a finite fraction of the energy. The threshold $\beta_{c2}$ is known exactly in parametric form (Proposition~\ref{prop:bc2}), and $\beta_{c1}$ and $\beta_{c2}$ are the only singular points of the free energy. The detachment is a second-order transition, with a jump of the susceptibility that tends to $-1$ at large $\delta$, and it becomes a jump to a separable state when $\delta\to\infty$. The closing of the gap is a fourth-order singularity of the free energy. The typical states are far from maximally entangled, with an entropy deficit of one nat per mode at large $\delta$, in contrast to the finite-dimensional case. On the invariant measure on all Gaussian states, the integral over the local unitaries is computed exactly for any number of modes (Theorem~\ref{thm:g}), so that the joint density of the symplectic eigenvalues is known in closed form. At large $n$ the energy constraint acts as a pressure, no eigenvalue detaches, the closing of the gap is the only transition, and half of the energy budget is stored in entanglement for the typical state. The comparison with qubits shows that the phase structure depends on which states are sampled.

Several points remain open. The free energy is known only through its derivative $h$. Finally, the analysis is limited to the balanced case $n_A=n_B$ at leading order in $n$; the unbalanced case, and finite-size corrections near the detachment, which are large, are not treated.

%%%%%%%%%%%%%%%%%%%%%%%%%%%%%%%%%%%%%%%%%%%%%%%%%%%%%%%%%%%%%%%

\appendix

\section{Elementary integrals}\label{app:int}

Let $s(y):=\sqrt{(b-y)(y-a)}$, $m:=\frac{a+b}2$, $r:=\frac{b-a}2$. The substitution $y=m+r\cos\theta$ gives $\int_a^b y^k\,\dd y/s(y)=\int_0^\pi(m+r\cos\theta)^k\dd\theta$, hence
\begin{equation}
\int_a^b\frac{\dd y}{s(y)}=\pi,\qquad\int_a^b\frac{y\,\dd y}{s(y)}=\pi m,\qquad\int_a^b\frac{y^2\dd y}{s(y)}=\pi\Big(m^2+\frac{r^2}2\Big).
\end{equation}
For $\varepsilon\ge0$ put $K_k(\varepsilon):=\int_a^by^k\ln(y+\varepsilon)\,\dd y/s(y)$ and $A:=m+\varepsilon$, $\Delta:=\sqrt{A^2-r^2}=\sigma_\varepsilon$, $q:=r/(A+\Delta)$. With $u=A+r\cos\theta$, so that $y=u-\varepsilon$, the Fourier expansion
\[
\ln(A+r\cos\theta)=\ln\frac{A+\Delta}2+2\sum_{k\ge1}\frac{(-1)^{k+1}}kq^k\cos k\theta
\]
gives $\int_0^\pi\ln u\,\dd\theta=\pi\ln\frac{A+\Delta}2$, $\int_0^\pi\cos\theta\ln u\,\dd\theta=\pi q$ and $\int_0^\pi\cos^2\theta\ln u\,\dd\theta=\frac\pi2\ln\frac{A+\Delta}2-\frac\pi4q^2$. Using $q=(A-\Delta)/r$, this leads to
\begin{align}
K_0(\varepsilon)&=2\pi\ln\frac{\sqrt{a+\varepsilon}+\sqrt{b+\varepsilon}}2,\\
K_1(\varepsilon)&=\pi m\ln\frac{m+\varepsilon+\sigma_\varepsilon}2+\pi(m+\varepsilon-\sigma_\varepsilon),\\
K_2(\varepsilon)&=\pi\Big(m^2+\frac{r^2}2\Big)\ln\frac{m+\varepsilon+\sigma_\varepsilon}2+\frac{2\pi mr^2}{m+\varepsilon+\sigma_\varepsilon}-\frac{\pi r^4}{4(m+\varepsilon+\sigma_\varepsilon)^2},
\end{align}
with $\sigma_\varepsilon=\sqrt{(a+\varepsilon)(b+\varepsilon)}$. Since $\ln(1+1/(\delta y))=\ln(y+\varepsilon)-\ln y$ with $\varepsilon=1/\delta$, the moments of Section~\ref{sec:onecut} are
\begin{equation}
M_k=\gamma\int_a^b\frac{y^k\dd y}{s(y)}-\beta\delta\,\big[K_k(\varepsilon)-K_k(0)\big],
\end{equation}
which, inserted in (C1)--(C3), give \eqref{eq:C1closed}--\eqref{eq:C3closed}.

%%%%%%%%%%%%%%%%%%%%%%%%%%%%%%%%%%%%%%%%%%%%%%%%%%%%%%%%%%%%%%%

\section{Full Gaussian manifold: derivations}\label{app:full}

In this appendix we derive the phase structure stated in Section~\ref{sec:fullphase}, starting from the weight $\Delta(\vec\nu)^2(E-\sum_k\nu_k)^{n^2+n-2}\ee^{n\beta S(\vec\nu)}$ obtained in Section~\ref{sec:exact}. Throughout, $E=E_A=E_B$ in the convention of Section~\ref{sec:model}, and $\delta=(E-n)/(2n)$.

%%%%%%%

\subsection{Large \texorpdfstring{$n$}{n}: the pressure}

With $\lambda_k=(\nu_k-1)/(E-n)$, $x_k=n\lambda_k$, the empirical density $\rho$ and $t=\int_0^\infty x\rho(x)\,\dd x=\sum_k\lambda_k$, the slack is $E-\sum_k\nu_k=2n\delta(1-t)$. Hence $(E-\sum_k\nu_k)^{n^2}\propto\exp[n^2\ln(1-t)]$, which is of the same order $n^2$ as the Coulomb repulsion. The effective functional is
\begin{equation}
F[\rho]:=\mathcal A[\rho]-\ln(1-t),\qquad t=\int_0^\infty x\rho(x)\,\dd x ,
\end{equation}
with $\mathcal A[\rho]$ the functional of Section~\ref{sec:hard} (potential $\mathsf U=-\beta\delta\phi$). Minimizing at fixed $t$ gives the singular integral equation \eqref{eq:sie2} with $\gamma$ as Lagrange multiplier, and $\partial \mathcal A_*/\partial t=-\gamma$ \eqref{eq:envelope}. The remaining minimization over $t$ is
\begin{equation}
\gamma(\beta,\delta,t)\,(1-t)=1,
\label{eq:selfcons}
\end{equation}
instead of the constraint $t=1$ of the signal--idler ensemble. All the families of solutions of Sections~\ref{sec:onecut}, \ref{sec:mp} and~\ref{sec:hard} are therefore reused, with $t$ selected by \eqref{eq:selfcons}: the soft-edge family with mean $t$ (conditions C1, C2 and $M_2/2\pi=t+(a+b)/2$) or the hard-edge family \eqref{eq:param}, where \eqref{eq:selfcons} becomes the scalar equation $\gamma(b)(1-t(b))=1$ for $b$. In both cases $t^*\in(0,1)$ and $1-t^*$ is the fraction of the energy stored in local squeezing.

\bigskip

Suppose an eigenvalue sits at $\lambda_1=\mu=O(1)$ while the rest forms a sea with $t_s:=\sum_{k\ge2}\lambda_k$. At order $n^2$ the outlier only enters through the slack, $\ln(1-t_s-\mu)$, which decreases with $\mu$. Hence $\mu=0$ is optimal for every $\beta$: no eigenvalue detaches in the full ensemble. The separable-like states are reached by shrinking the sea instead, $t^*\to0$, and the energy $E$ is stored in local squeezing at no entropic cost.

%%%%%%%%%%%%

\subsection{Large energy}

For $\delta\to\infty$ the potential is $W=\gamma-\beta/x$ and the solutions of Sections~\ref{sec:mp} and~\ref{sec:hard} with mean $t$ are obtained from those at $t=1$ by the scaling $x\to tx$, $\gamma\to\gamma/t$. Then \eqref{eq:selfcons} gives:
\begin{itemize}
\item soft-edge phase, $\beta\gg\delta^{-1/2}$: $\gamma=(1+\beta)/t$ and
\begin{equation}
t^*=\frac{1+\beta}{2+\beta},\qquad \rho(x)=\frac{1+\beta}{2\pi t x}\sqrt{(b-x)(x-a)},\qquad a,b=t\Big(1\mp\frac1{\sqrt{1+\beta}}\Big)^2;
\end{equation}
\item hard-edge phase, $-2<\beta\lesssim\delta^{-1/2}$: $\gamma=(2+\beta)^2/(4t)$, $b=8t/(2+\beta)$ and
\begin{equation}
t^*=\frac{(2+\beta)^2}{4+(2+\beta)^2}.
\end{equation}
\end{itemize}
At $\beta=0$ both give $t^*=\frac12$, $b=2$, $\gamma=2$, i.e.\ the Marchenko--Pastur law of mean $\frac12$ (the same shape as in the signal--idler ensemble), and they have the same first derivative $t'(0)=\frac14$. The typical state therefore has $\langle\nu-1\rangle_\rho=\delta$: half of the energy budget is stored in entanglement. For $n=1$ this is the exact mean of the uniform distribution of $\nu\in[1,E]$. At $\beta\to-2^+$ one has $t^*\to0$, and for $\beta<-2$ the large-$\delta$ solution has $t^*=0$.

%%%%%%%%%%

\subsection{Finite energy}

For finite $\delta$ the equation \eqref{eq:selfcons} was solved numerically. The result was checked against the direct minimization of the discrete action (minimization over the $n$ eigenvalues and the slack, with weight $\Delta^2(E-\sum\nu)^{n^2+n-2}\ee^{n\beta S}$). The quantity $h=\partial f/\partial\beta$ is computed from \eqref{eq:hformula} with $(\gamma,t)=(1/(1-t^*),t^*)$; the differences from the discrete values decrease as $1/n$. Figure~\ref{fig:full} shows $t^*(\beta)$ and the densities.

The behavior found numerically can be established analytically. The functional $F$ is strictly convex, because $\mathcal A$ is strictly convex on normalized densities and $-\ln(1-t)$ is a convex function of the linear functional $t$. The equilibrium density is therefore unique for every $\beta$ and $\delta$, and there can be no coexisting minima, hence no first-order transition.

\begin{proposition}\label{prop:fullhard}
Let $\beta_{c1}(\delta)$ be defined by Eq.~\eqref{eq:fullbc}; it is unique and positive.
For every $\beta<\beta_{c1}$ the equilibrium density has a hard edge, its right edge $b$ is the unique solution of
\begin{equation}
\Theta(b,\beta):=\gamma(b)\,\big(1-t(b)\big)-1=0
\end{equation}
on the branch with non-negative density, and $b$, $t^*$ and $h$ are analytic in $\beta$. In particular, there is no detachment and no other singularity below $\beta_{c1}$.
\end{proposition}

\begin{proof}
The right-hand side of \eqref{eq:fullbc} decreases monotonically from $\infty$ to $0$ as $\beta_{c1}$ goes from $0$ to $\infty$, which gives existence and uniqueness of $\beta_{c1}$. Differentiating \eqref{eq:H1closed} one finds the identity
\begin{equation}\label{eq:gammaprime}
\gamma'(b)=-\frac{16}{b^2}\,t'(b),
\end{equation}
so that
\begin{equation}
\partial_b\Theta=-t'(b)\Big[\frac{16\,(1-t)}{b^2}+\gamma\Big].
\end{equation}
Writing $\ln(1+\varepsilon/y)=\int_0^\varepsilon\dd u/(y+u)$ in \eqref{eq:densityHE}, the hard-edge density takes the form
\begin{equation}
\rho(x)=\frac1{2\pi}\sqrt{\frac{b-x}x}\,\Big[\gamma-\beta\delta\int_0^\varepsilon\sqrt{\frac u{b+u}}\,\frac{\dd u}{x+u}\Big].
\end{equation}
For $\beta\le0$ it is therefore non-negative if $\gamma\ge0$. For $\beta>0$ the term in brackets increases with $x$, so $\rho\ge0$ if and only if $J_0\ge0$, i.e.\ $b\le b_J:=4\varepsilon(\beta+1)/\beta^2$.

For small $b$ one has $\gamma\simeq4/b$ and $t\to0$, so that $\Theta>0$. We now exhibit a point where $\Theta\le0$. For $\beta<-2$ it is $b_0$, where $\gamma=0$; we have $b_0<b^*$ (Proposition~\ref{prop:fold}), so that $t'>0$ on $(0,b_0)$. For $-2\le\beta\le0$, $t$ is increasing and unbounded, and $\Theta<0$ at $t=1$. For $0<\beta<\beta_{c1}$ one has $t'>0$, and at $b=b_J$, where $t=\varepsilon(3\beta+2)/(2\beta^2)$ and $\gamma=\beta\delta\ln(1+\beta)$,
\begin{equation}
\Theta=\ln(1+\beta)\Big[\beta\delta-\frac{3\beta+2}{2\beta}\Big]-1,
\end{equation}
which is negative precisely because $\beta<\beta_{c1}$. In all cases there is a root with $\gamma>0$, $t<1$ and non-negative density, where $\partial_b\Theta<0$. It is the equilibrium by convexity, and it is analytic in $\beta$ by the implicit function theorem.
\end{proof}

For $\beta<-2$ the solution obeys $t^*<t_0<t_{\max}$, hence, for every $\delta$,
\begin{equation}
\langle\nu-1\rangle_\rho=2\delta\,t^*<\frac1{|\beta+2|}.
\end{equation}
The state becomes separable as $\beta\to-\infty$ collectively: all the symplectic eigenvalues approach the vacuum. The point $\beta=-2$ is only a crossover at finite $\delta$; it becomes singular in the large-$\delta$ limit, where $t^*\sim(2+\beta)^2/4$ vanishes.

\begin{proposition}\label{prop:fullgap}
The gap closes at the value $\beta_{c1}$ of Eq.~\eqref{eq:fullbc}, with
\begin{equation}
b_{c1}=\frac{4(\beta_{c1}+1)}{\delta\beta_{c1}^2},\qquad t_{c1}=\frac{3\beta_{c1}+2}{2\delta\beta_{c1}^2},\qquad\gamma_{c1}=\beta_{c1}\delta\ln(1+\beta_{c1}),
\end{equation}
and the free energy is singular there at fourth order.
\end{proposition}

\begin{proof}
At $a=0$ one has $J_0=0$, i.e.\ $b=b_J$, and $\Theta(b_J,\beta)=0$ gives \eqref{eq:fullbc}. For the order of the transition, the argument of Proposition~\ref{prop:gap} applies with $\Phi$ replaced by its minimum over $t$ including the term $-\ln(1-t)$: the formula for $\partial_a\Phi$ is unchanged, the explicit $q$-derivatives of the equations for $(b,\gamma,t)$ vanish at $q=0$, and their Jacobian is nonsingular because $\partial_b\Theta\neq0$. Hence $m_q=2\pi\beta_{c1}\delta/\sqrt{b_{c1}}\neq0$, and it remains to show that $m_\beta<0$. From \eqref{eq:J0closed}, at $\beta=\beta_{c1}$,
\begin{equation}
m_\beta=\frac{2\pi}{b}\Big[-\frac2\beta-\frac{\delta\beta^2}{2(\beta+2)}\,\frac{\dd b}{\dd\beta}\Big],\qquad\frac{\dd b}{\dd\beta}=-\frac{\partial_\beta\Theta}{\partial_b\Theta}.
\end{equation}
Here $\partial_\beta\Theta=(1-t)\,\partial_\beta\gamma-\gamma\,\partial_\beta t$, with $\partial_\beta\gamma=\delta\,[\ln(1+\beta)-\beta/(1+\beta)]>0$, $\partial_\beta t=\varepsilon/(2\beta^2)$, and $|\partial_b\Theta|\ge\gamma\,t'$, $t'=(\beta+1)/[2(\beta+2)]$. Therefore
\begin{equation}
\delta\,\frac{\dd b}{\dd\beta}\ge-\delta\,\frac{\partial_\beta t}{t'}=-\frac{\beta+2}{\beta^2(\beta+1)}>-\frac{4(\beta+2)}{\beta^3},
\end{equation}
which gives $m_\beta<0$. Then $f_{\rm soft}-f_{\rm hard}=C\,d^4(1+O(d))$ with $C=b_{c1}m_\beta^4/(24\pi^2m_q^2)>0$.
\end{proof}

\begin{proposition}\label{prop:fullsoft}
For every $\beta>\beta_{c1}$ the equilibrium density is supported on a single interval $[a,b]$ with $a>0$ and soft edges, and $a$, $b$, $t^*$ and $h$ are analytic in $\beta$. Hence, for every $\delta>0$, $\beta_{c1}$ is the only singular point of the free energy on the whole real line.
\end{proposition}

\begin{proof}
\emph{One interval.} The equilibrium density minimizes $\mathcal A[\rho]+\gamma\langle x\rangle_\rho$ over normalized densities, with $\gamma=1/(1-t^*)>1$. This is a weighted equilibrium problem with external field proportional to $V(x):=\mathsf U(x)+\gamma x$, which is strictly convex on $[0,\infty)$ for $\beta>0$, because $V''(x)=\beta/[x(x+\varepsilon)]$. Therefore its support is an interval $[a,b]$ (Theorem~IV.1.10 of Ref.~\cite{safftotik}).

\emph{The interval does not reach the wall.} Suppose $a=0$. Then $b$ solves $\Theta(b,\beta)=0$ with $J_0\ge0$, i.e.\ $b\le b_J$. For $\beta>0$, $\gamma(b)$ decreases and $t(b)$ increases, see \eqref{eq:gammaprime}. Since $\beta>\beta_{c1}$, Eq.~\eqref{eq:fullbc} implies $\delta>(3\beta+2)/(2\beta^2)$, i.e.\ $t(b_J)<1$. Hence for all $b\le b_J$
\begin{equation}
\Theta(b,\beta)\ge\Theta(b_J,\beta)=\beta\ln(1+\beta)\Big[\delta-\frac{3\beta+2}{2\beta^2}\Big]-1>0,
\end{equation}
where the last inequality is again equivalent to $\beta>\beta_{c1}$. This is a contradiction, so $a>0$.

\emph{Analyticity.} Set $a=m-r$, $b=m+r$ and
\begin{equation}
\mathcal G(m,r;\gamma,\beta):=\frac1\pi\int_0^\pi V(m+r\cos\theta)\,\dd\theta-2\ln r .
\end{equation}
The conditions (C1) and (C2) are $\partial_m\mathcal G=0$ and $\partial_r\mathcal G=0$. The Hessian of $\mathcal G$ in $(m,r)$ is positive definite, since
\begin{equation}
\frac1\pi\int_0^\pi V''(m+r\cos\theta)\,(\dd m+\cos\theta\,\dd r)^2\,\dd\theta+\frac{2\,\dd r^2}{r^2}>0 .
\end{equation}
By the implicit function theorem, $m$ and $r$, and therefore the sea mean $t(\gamma,\beta)$, are analytic in $(\gamma,\beta)$. It remains to solve $\gamma\,[1-t(\gamma,\beta)]=1$. The minimum of $\mathcal A[\rho]+\gamma\langle x\rangle_\rho$ is concave in $\gamma$ and its derivative is $t$, so that $\partial_\gamma t\le0$. Consequently
\begin{equation}
\partial_\gamma\big\{\gamma\,[1-t(\gamma,\beta)]\big\}=1-t-\gamma\,\partial_\gamma t\ge1-t>0,
\end{equation}
and $\gamma$, hence $a$, $b$, $t^*$ and $h$, are analytic in $\beta$. Together with Propositions~\ref{prop:fullhard} and~\ref{prop:fullgap}, this gives the last statement.
\end{proof}

\begin{remark}\label{rem:sisoft}
The same argument applies to the signal--idler ensemble for $\beta>\beta_{c1}$, with $\beta_{c1}$ given by \eqref{eq:bc1} and $t=1$. There $t(b_J)<1$ excludes a hard edge, and one needs $\partial_\gamma t<0$ strictly to solve $t(\gamma,\beta)=1$. Differentiating the saddle-point equation in $\gamma$ shows that $\partial_\gamma\rho$ is a nonvanishing signed measure of zero mass, and $\partial_\gamma t=2\iint\ln|x-y|\,\partial_\gamma\rho(x)\,\partial_\gamma\rho(y)\,\dd x\,\dd y<0$. Hence the signal--idler free energy has no singularity above $\beta_{c1}$.
\end{remark}

Expanding \eqref{eq:fullbc} at large $\delta$, with $\nu=\delta^{-1/2}$, gives
\begin{equation}
\beta_{c1}=\sqrt2\,\nu+\nu^2+\tfrac{5\sqrt2}{24}\nu^3-\tfrac1{24}\nu^4+O(\nu^5),
\end{equation}
so that $\beta_{c1}\simeq\sqrt2\,\delta^{-1/2}$, larger by a factor $\sqrt2$ than in the signal--idler ensemble.

%%%%%%%%%%

\subsection{Typical entanglement}

At $\beta=0$ the entropy deficit $h(0)=(S_{\max}-S_{\rm typ})/n$ is computed from the Marchenko--Pastur density of mean $\frac12$. For large $\delta$, $S/n\simeq\ln(\delta/2)$ against $S_{\max}/n\simeq\ln\delta+1$, so that the deficit is $1+\ln2$ per mode. The typical entanglement is thus lower on the full manifold, by $\ln2$ per mode at large $\delta$, since only half of the energy budget goes into $\sum_k(\nu_k-1)$.

%%%%%%%%%%%%%


\begin{thebibliography}{99}

\bibitem{lubkin} E. Lubkin, Entropy of an $n$-system from its correlation with a $k$-reservoir, J. Math. Phys. \textbf{19}, 1028 (1978).

\bibitem{lloyd} S. Lloyd and H. Pagels, Complexity as thermodynamic depth, Ann. Phys. \textbf{188}, 186 (1988).

\bibitem{page} D. N. Page, Average entropy of a subsystem, Phys. Rev. Lett. \textbf{71}, 1291 (1993).

\bibitem{sen} S. Sen, Average entropy of a quantum subsystem, Phys. Rev. Lett. \textbf{77}, 1 (1996).

\bibitem{hayden} P. Hayden, D. W. Leung and A. Winter, Aspects of generic entanglement, Commun. Math. Phys. \textbf{265}, 95 (2006).

\bibitem{facchi08} P. Facchi, U. Marzolino, G. Parisi, S. Pascazio and A. Scardicchio, Phase transitions of bipartite entanglement, Phys. Rev. Lett. \textbf{101}, 050502 (2008).

\bibitem{depasquale} A. De Pasquale, P. Facchi, G. Parisi, S. Pascazio and A. Scardicchio, Phase transitions and metastability in the distribution of the bipartite entanglement of a large quantum system, Phys. Rev. A \textbf{81}, 052324 (2010).

\bibitem{nadal} C. Nadal, S. N. Majumdar and M. Vergassola, Phase transitions in the distribution of bipartite entanglement of a random pure state, Phys. Rev. Lett. \textbf{104}, 110501 (2010).

\bibitem{nadal11} C. Nadal, S. N. Majumdar and M. Vergassola, Statistical distribution of quantum entanglement for a random bipartite state, J. Stat. Phys. \textbf{142}, 403 (2011).

\bibitem{facchi2013} P. Facchi, G. Florio, G. Parisi, S. Pascazio and K. Yuasa, Entropy-driven phase transitions of entanglement, Phys. Rev. A \textbf{87}, 052324 (2013).

\bibitem{dahlsten} O. C. O. Dahlsten, C. Lupo, S. Mancini and A. Serafini, Entanglement typicality, J. Phys. A: Math. Theor. \textbf{47}, 363001 (2014).

\bibitem{serafini} A. Serafini, \emph{Quantum Continuous Variables: A Primer of Theoretical Methods} (CRC Press, Boca Raton, 2017).

\bibitem{lupo} C. Lupo, S. Mancini, A. De Pasquale, P. Facchi, G. Florio and S. Pascazio, Invariant measures on multimode quantum Gaussian states, J. Math. Phys. \textbf{53}, 122209 (2012).

\bibitem{serafini07a} A. Serafini, O. C. O. Dahlsten and M. B. Plenio, Teleportation fidelities of squeezed states from thermodynamical state space measures, Phys. Rev. Lett. \textbf{98}, 170501 (2007).

\bibitem{serafini07b} A. Serafini, O. C. O. Dahlsten, D. Gross and M. B. Plenio, Canonical and micro-canonical typical entanglement of continuous variable systems, J. Phys. A: Math. Theor. \textbf{40}, 9551 (2007).

\bibitem{fukuda} M. Fukuda and R. K\"onig, Typical entanglement for Gaussian states, J. Math. Phys. \textbf{60}, 112203 (2019).

\bibitem{tricomi} F. G. Tricomi, \emph{Integral Equations} (Pure Appl. Math. V, Interscience, London, 1957).

\bibitem{marchenko} V. A. Marchenko and L. A. Pastur, Distribution of eigenvalues for some sets of random matrices, Math. USSR Sb. \textbf{1}, 457 (1967).

\bibitem{dyson} F. J. Dyson, Statistical theory of the energy levels of complex systems. I, J. Math. Phys. \textbf{3}, 140 (1962).

\bibitem{mehta} M. L. Mehta, \emph{Random Matrices}, 3rd ed. (Elsevier, Amsterdam, 2004).

\bibitem{forrester} P. J. Forrester, \emph{Log-Gases and Random Matrices} (Princeton University Press, Princeton, 2010).

\bibitem{safftotik} E. B. Saff and V. Totik, \emph{Logarithmic Potentials with External Fields} (Springer, Berlin, 1997).

\bibitem{dh} J. J. Duistermaat and G. J. Heckman, On the variation in the cohomology of the symplectic form of the reduced phase space, Invent. Math. \textbf{69}, 259 (1982).

\bibitem{pratowu} E. Prato and S. Wu, Duistermaat--Heckman measures in a non-compact setting, Compositio Math. \textbf{94}, 113 (1994).

\bibitem{siegel} C. L. Siegel, Symplectic geometry, Amer. J. Math. \textbf{65}, 1 (1943).

\bibitem{dean06} D. S. Dean and S. N. Majumdar, Large deviations of extreme eigenvalues of random matrices, Phys. Rev. Lett. \textbf{97}, 160201 (2006).

\bibitem{dean08} D. S. Dean and S. N. Majumdar, Extreme value statistics of eigenvalues of Gaussian random matrices, Phys. Rev. E \textbf{77}, 041108 (2008).

\bibitem{majumdarvergassola} S. N. Majumdar and M. Vergassola, Large deviations of the maximum eigenvalue for Wishart and Gaussian random matrices, Phys. Rev. Lett. \textbf{102}, 060601 (2009).

\bibitem{majumdarschehr} S. N. Majumdar and G. Schehr, Top eigenvalue of a random matrix: large deviations and third order phase transition, J. Stat. Mech. \textbf{2014}, P01012 (2014).

\bibitem{gw} D. J. Gross and E. Witten, Possible third-order phase transition in the large-$N$ lattice gauge theory, Phys. Rev. D \textbf{21}, 446 (1980).

\end{thebibliography}
\end{document}